\documentclass[pdflatex,sn-mathphys-num]{sn-jnl}% Math and Physical Sciences Numbered Reference Style

\usepackage{graphicx}%
\usepackage{multirow}%
\usepackage{amsmath,amssymb,amsfonts}%
\usepackage{amsthm}%
\usepackage{mathrsfs}%
\usepackage[title]{appendix}%
\usepackage{xcolor}%
\usepackage{textcomp}%
\usepackage{manyfoot}%
\usepackage{booktabs}%
\usepackage{algorithm}%
\usepackage{algorithmicx}%
\usepackage{algpseudocode}%
\usepackage{listings}%

\theoremstyle{thmstyleone}%

\theoremstyle{thmstyletwo}%

\theoremstyle{thmstylethree}%

\begin{document}

\title[TANGO for Polymer Network Constitutive Laws]{Topology-Aware Neural Graph Operator (TANGO): Learning the topology–mechanics map of disordered polymer networks}

%%=============================================================%%
%% AUTHOR LIST -- update with full author info before submission
%%=============================================================%%
\author[1]{\fnm{Arman} \sur{Moussavi}}\email{armanmoussavi2027@u.northwestern.edu}

\author[2]{\fnm{Ahmet Burak} \sur{Yildirim}}\email{AhmetYildirim2028@u.northwestern.edu}

\author*[1,2]{\fnm{Sinan} \sur{Keten}}\email{s-keten@northwestern.edu}

\affil*[1]{\orgdiv{Department of Civil and Environmental Engineering}, \orgname{Northwestern University}, \orgaddress{\city{Evanston}, \postcode{60201}, \state{IL}, \country{USA}}}

\affil*[2]{\orgdiv{Department of Mechanical Engineering}, \orgname{Northwestern University}, \orgaddress{\city{Evanston}, \postcode{60201}, \state{IL}, \country{USA}}}

%%==================================%%
%% ABSTRACT (150 word limit)
%%==================================%%

\abstract{
The disordered molecular connectivity of crosslinks and entanglements governs polymer network mechanics, making their topology-to-constitutive-response relationship difficult to model and exploit for design. Molecular simulation can resolve this relationship but remains costly for design-scale exploration. Machine-learning models typically compress network structure into averaged variables or predict individual properties. We introduce TANGO, a topology-aware neural graph operator that learns from coarse-grained end-linked polymer mechanical deformation simulations to map an undeformed topology, conditioned on strain, to its stress response. TANGO captures elasticity, strain hardening, and fracture in a single forward pass with predictive uncertainty. Its learned representation organizes networks by constraint density and connectivity, revealing when structural novelty limits reliability. TANGO evaluates 20,000 topologies at over seven orders of magnitude lower cost than simulation. Most importantly, TANGO enables inverse design from mechanics to molecular structure, identifying networks whose independently simulated responses reproduce target curves.
}

% \keywords{graph neural networks, neural operators, polymer networks, constitutive modeling, coarse-grained molecular dynamics, inverse design}

\maketitle

% % ============================================================
% \section{Main}\label{sec:main}
% % ============================================================

\begin{figure*}[t]
\centering
\includegraphics[width=1\textwidth]{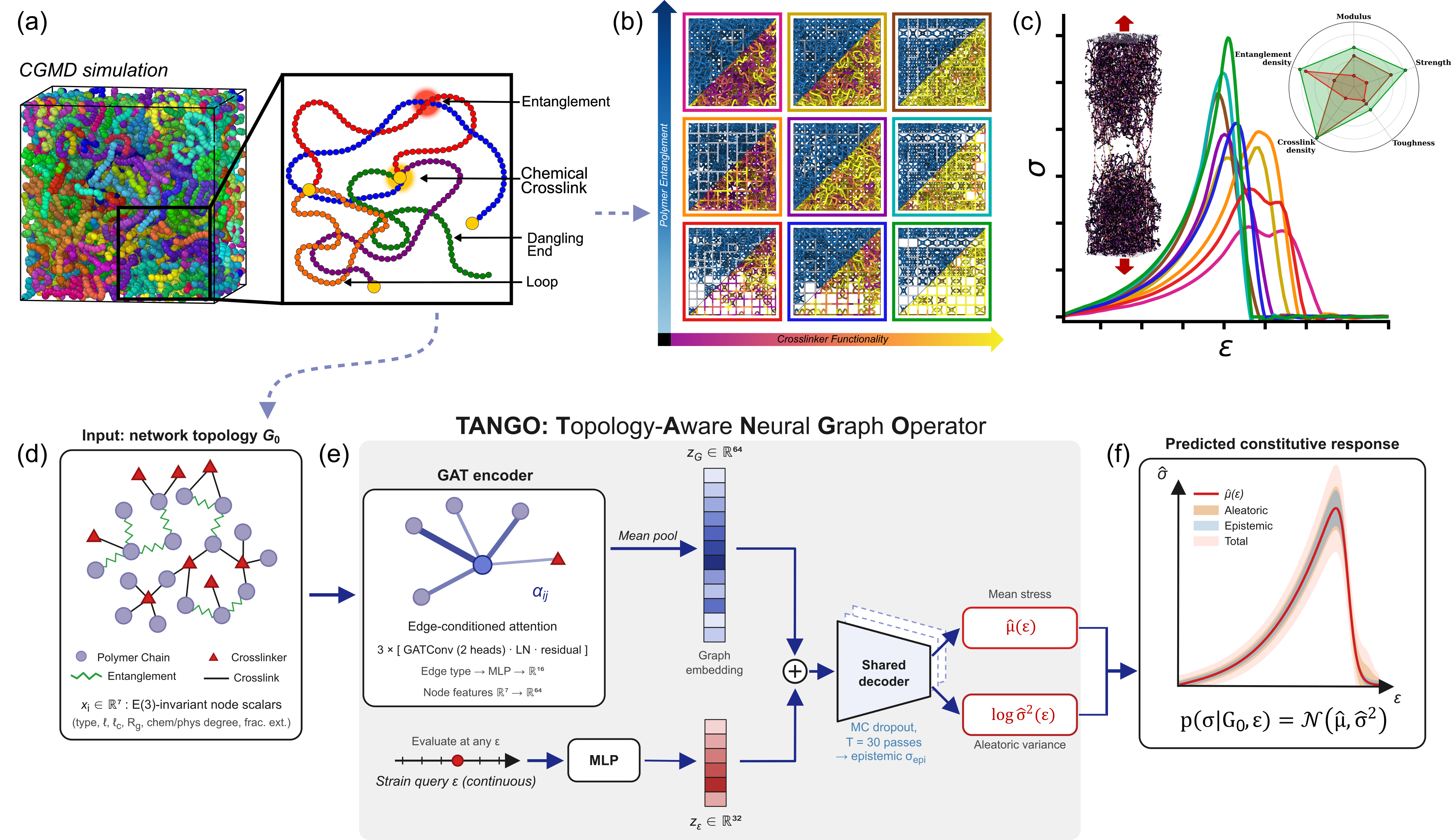}
\caption{\textbf{The TANGO framework, from disordered polymer network topology to constitutive prediction and design.}
\textbf{(a)} Coarse-grained molecular dynamics (CGMD) snapshot of a disordered polymer network, with a magnified view highlighting the topological features that govern mechanical response.
\textbf{(b)} Space of pre-relaxation network structures characterized by crosslinker functionality and polymer entanglement. Slice color gradients reflect each distribution, and outline colors are keyed to the curves in (c).
\textbf{(c)} Ground-truth constitutive data generated by uniaxial tensile deformation of each network in CGMD. Mechanical descriptors (modulus, strength, work to failure) are extracted from the resulting curves and related to crosslink and entanglement density (inset).
\textbf{(d)} Graph representation $\mathcal{G}_0$ of the network, in which polymer chains and crosslinkers are encoded as nodes carrying $E(3)$-invariant constituent descriptors, while distinct edge types represent chemical crosslinks and physical entanglements.
\textbf{(e)} TANGO learns the strain-conditioned operator via attention-based message passing over the network graph, with the graph embedding concatenated to a continuous strain embedding before decoding.
\textbf{(f)} TANGO predicts stress as a Gaussian, $p(\sigma\mid\mathcal{G}_0,\varepsilon)=\mathcal{N}(\hat{\mu},\hat{\sigma}^2)$, with a decomposition of predictive uncertainty into aleatoric and epistemic contributions.
}
\label{fig:architecture}
\end{figure*}

The mechanics of disordered materials emerge from the interplay between constituent properties and the larger-scale structure formed by their connections. In polymer networks, monomer chemistry sets the stiffness, extensibility, and rupture strength of individual chains, while their collective arrangement governs how these molecular properties translate into macroscopic behavior \cite{rubinstein2002elasticity}. Consequently, networks assembled from identical molecular constituents can exhibit strikingly different stiffness, strength, and toughness depending on their topology. Loop defects, for example, reduce the number of elastically active chains, lowering the elastic modulus far below classical network-theory predictions \cite{zhong2016quantifying}. Entanglements can also create pathways for load transfer, promoting exceptional toughness and fatigue resistance \cite{kim2021fracture} (Fig.~\ref{fig:architecture}a). The influence of topology extends well beyond polymers, shaping the mechanical response of disordered matter across length scales, from fibrous biological tissues to architected metamaterials \cite{storm2005nonlinear, indurkar2022predicting}. Despite its fundamental role, a predictive framework that connects heterogeneous network topology to macroscopic mechanical behavior and enables the inverse design of material network structures has yet to be established.

Classical constitutive theories grounded in statistical mechanics parameterize polymer networks by mean-field descriptors, such as density of elastically active strands and an effective tube diameter representing entanglement constraints \cite{flory1953principles,arruda1993three,rubinstein2002elasticity}. Because each descriptor is an average over the network, structures that differ in how their crosslinks and entanglements are arranged can carry identical parameters while responding differently under load \cite{zhong2016quantifying,kim2021fracture}. Phenomenological hyperelastic models discard structural parameterization entirely, so structure enters only through fitted coefficients \cite{ogden1997non,gent1996new}. Coarse-grained molecular dynamics (CGMD) resolves molecular-scale heterogeneity explicitly \cite{kremer1990dynamics,arora2021coarse,ge2021effects}, but its cost makes large-scale screening and iterative inverse design prohibitively expensive (Fig.~\ref{fig:architecture}b,c). Data-driven constitutive models partially bridge this gap, learning stress--strain relationships directly from simulation or experimental data \cite{kirchdoerfer2016data,mozaffar2019deep,linka2021constitutive,vlassis2020geometric}. Yet these approaches are typically developed for fixed material systems and take strain or loading history as inputs, leaving network structure out of the model. Topology therefore remains embedded within the training data instead of explicitly represented and accessible for optimization.

Bridging this gap requires a model that places network structure at the center of the learning problem. Graph neural networks (GNNs) operate directly on connectivity graphs while respecting the symmetries of physical systems \cite{gilmer2017neural,velivckovic2017graph,battaglia2018relational,reiser2022graph}. In materials science, researchers have mostly predicted scalar properties of molecules and crystals \cite{xie2018crystal,chen2023md,wieder2020compact,wu2018moleculenet}, leaving continuous mechanical responses under deformation largely unexplored. Neural operators offer a complementary perspective by learning mappings between function spaces \cite{li2020fourier,lu2021learning,kovachki2023neural,li2020neural,yang2021seismic}. However, existing architectures target continuum fields on regular grids and do not naturally accommodate discrete, disordered topologies. The unresolved challenge is therefore an efficient, direct mapping from disordered network structure to its full nonlinear constitutive response, with the fidelity required for large-scale exploration and inverse design.

To address this challenge, TANGO (Topology-Aware Neural Graph Operator) translates discrete polymer network topologies into continuous mechanical response functions through a graph-based operator-learning framework. Conditioned on an undeformed network graph $\mathcal{G}_0$, TANGO learns the probabilistic operator $\mathcal{G}_\theta:(\mathcal{G}_0,\varepsilon)\mapsto p(\sigma\mid\mathcal{G}_0,\varepsilon)$, which predicts the complete stress--strain response in a single forward pass (Fig.~\ref{fig:architecture}d--f). Trained on CGMD tensile loading of end-linked polymer networks (Fig.~\ref{fig:architecture}b,c), the formulation provides three capabilities for topology-driven materials design. First, it predicts the entire trajectory spanning elastic, strain-stiffening, and failure regimes, so modulus, ultimate strength, and work to failure follow as functionals of one predicted response instead of separate regression targets. These are protocol-consistent quantities defined at the training cell size, temperature, and strain rate, not rate- or size-independent material constants. Second, it provides aleatoric and epistemic uncertainty estimates that serve as reliability measures for downstream search \cite{gal2016dropout,kendall2017uncertainties,lakshminarayanan2017simple}. Third, by reducing evaluation cost by over seven orders of magnitude relative to CGMD, it makes topology a practical design variable for surrogate-guided design validated against high-fidelity simulation \cite{kumar2020inverse,bessa2019bayesian,gu2018bioinspired}.

% ============================================================
\section{Results}\label{sec:results}
% ============================================================

\subsection{Generation of polymer networks with diverse topologies and mechanical responses}\label{sec:dataset_results}

Training a topology-to-constitutive-law surrogate requires polymer networks with systematically varied structures paired with resolved mechanical responses. \textsc{TOPON}~\cite{topon_preprint,topon_zenodo}, a Python package that translates graph-theoretical polymer topologies into physically realizable structures for coarse-grained molecular dynamics (CGMD), generated 2,000 end-linked networks across four chain lengths ($N = 20$, $50$, $80$, and $100$). These range from well below to slightly above the Kremer--Grest entanglement length ($N_e \approx 85$ \cite{hoy2009topological}), yielding $0.24 \pm 0.06$, $0.64 \pm 0.10$, $0.82 \pm 0.10$, and $0.91 \pm 0.09$ entanglements per chain, respectively. Crosslinker functionality varies independently from $3.28$ to $5.98$ (Supplementary Fig.~1a,b).

Each network was relaxed until its conformational statistics became stationary and then deformed in uniaxial tension along $z$ to failure, yielding the engineering stress--strain response $\sigma(\varepsilon)$. All simulations were performed in LAMMPS~\cite{thompson2022lammps}. The dataset spans compliant, brittle, stiff, and highly ductile networks, with approximately 154-fold, 23-fold, and 10-fold variation in shear modulus, tensile strength, and work to failure, respectively (Supplementary Fig.~1c--e; \textit{Methods}, Section~\ref{sec:dataset}).

\subsection{Translating polymer networks into graph representations}\label{sec:graph}

Each network is represented as a heterogeneous graph that preserves its load-transmitting pathways (Fig.~\ref{fig:architecture}d). Polymer chains and crosslinkers form the nodes, and covalent crosslinks and physical entanglements form two distinct edge types because they transmit force differently. A crosslink tethers a strand end to a junction, whereas a trapped entanglement restricts transverse motion, lets strands slide along one another, and releases if a neighbor ruptures. Unlike spring-network and slip-spring models, which place strands on edges \cite{likhtman2005single,you2024model}, assigning chains to nodes lets message passing refine each strand's state and represents entanglements without slip-link constructs. Each node carries seven $E(3)$-invariant features describing its identity, geometry, and connectivity, so predictions do not depend on network orientation (\textit{Methods}, Section~\ref{sec:graph_rep}).

\subsection{The TANGO operator}\label{sec:overview}

TANGO treats constitutive prediction as a strain-conditioned operator on discrete connectivity graphs rather than regular spatial grids (Fig.~\ref{fig:architecture}d--f). At fixed composition and loading protocol, the undeformed topology alone distinguishes one network from another, but repeated deformation of the same network yields different realizations, so the target is a distribution over stress, $\mathcal{G}_\theta:(\mathcal{G}_0,\varepsilon)\mapsto p(\sigma\mid\mathcal{G}_0,\varepsilon)$. Three edge-conditioned graph attention layers propagate information along crosslinks and entanglements, weighting each differently, and pooling yields a graph embedding $\mathbf{z}_G$. A small multilayer perceptron lifts the strain query into $\mathbf{z}_\varepsilon$, and a shared decoder maps the concatenated embeddings to the mean stress and its aleatoric variance. Monte Carlo dropout adds an epistemic estimate, separating irreducible simulation variability from limited data (\textit{Methods}, Sections~\ref{sec:architecture}--\ref{sec:uq}). Because the graph is encoded once and queried at any strain, modulus, strength, and work to failure follow from the predicted curve with no further simulation.

% ------------------------------------------------------------
\subsection{Constitutive law prediction across polymer network topologies}\label{sec:constitutive}
% ------------------------------------------------------------

\begin{figure*}[t]
\centering
\includegraphics[width=\textwidth]{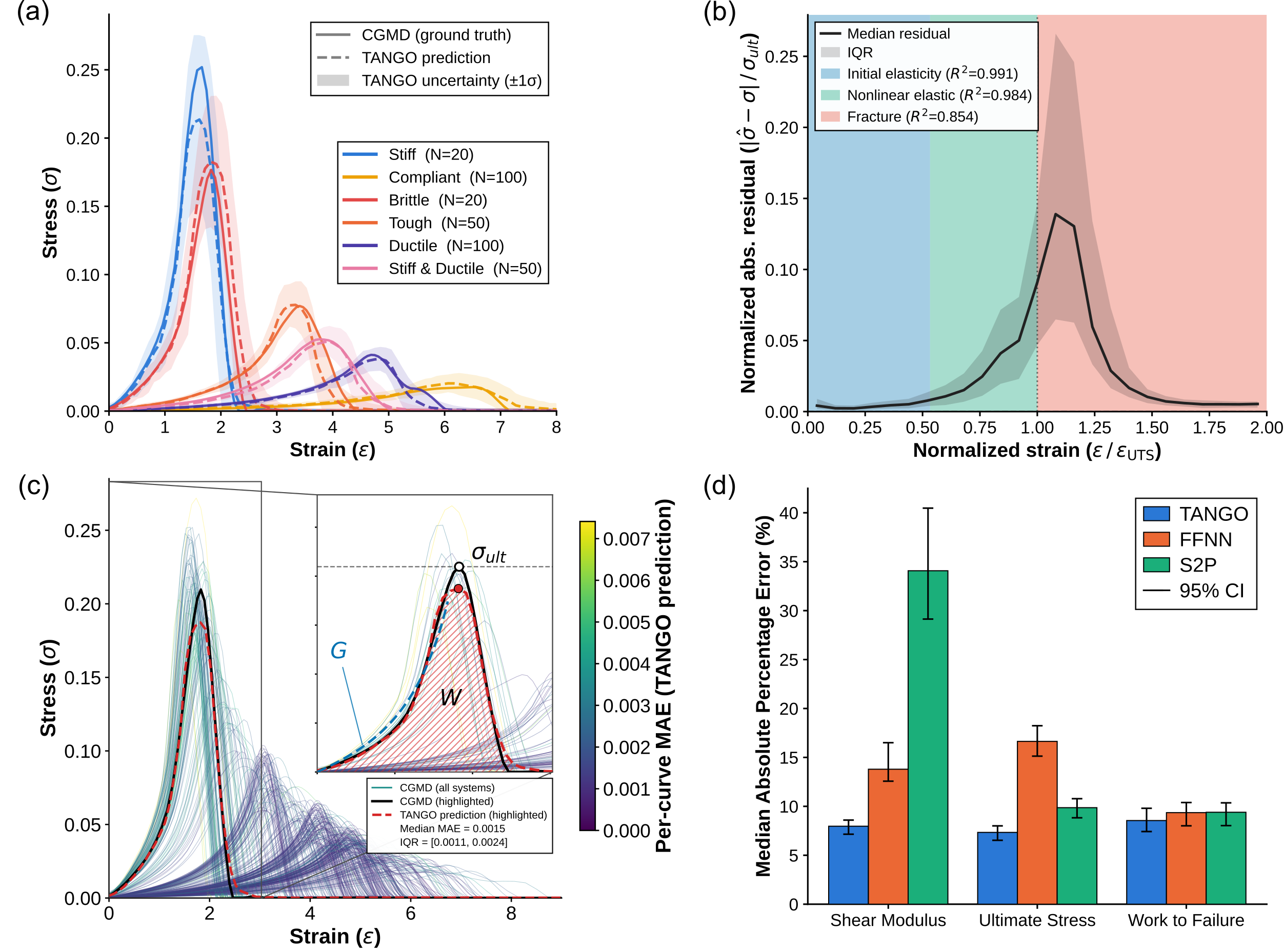}
\caption{\textbf{TANGO predicts full constitutive responses across diverse polymer network topologies.} \textbf{(a)} Six mechanical archetypes from the held-out test set. CGMD ground truth (solid) is overlaid with TANGO predictions (dashed); shaded bands span $\pm1\sigma_\mathrm{tot}$ of the predicted response. \textbf{(b)} Absolute prediction residual along the deformation path for the held-out test set, with strain normalized by the ultimate strain $\varepsilon_{\mathrm{UTS}}$ of each curve and residuals normalized by the corresponding ultimate stress $\sigma_{\mathrm{ult}}$. The line gives the median across curves and the band spans the interquartile range ($n=400$ test networks). Shading marks the initial elastic, nonlinear elastic, and fracture regimes, with the coefficient of determination reported for each. \textbf{(c)} All held-out CGMD responses colored by per-curve mean absolute error of their TANGO prediction. The inset highlights a representative system and the engineering quantities extracted from the predicted curve, including the shear modulus $G$, ultimate stress $\sigma_{\mathrm{ult}}$, and work to failure $W$. \textbf{(d)} Median absolute percentage error for the shear modulus, ultimate stress, and work to failure. Properties are extracted post hoc from the predicted curves (TANGO, FFNN) or predicted directly (S2P). Error bars give the $95\%$ confidence interval.}
\label{fig:fig2}
\end{figure*}

Figure~\ref{fig:fig2}a shows six mechanical archetypes from the held-out test set, ranging from stiff, brittle short-chain networks ($N{=}20$) that fail below $\varepsilon{=}2$ to compliant, ductile long-chain networks ($N{=}100$) that sustain deformation beyond $\varepsilon{=}7$. The archetypes do not partition cleanly by chain length. Networks of identical chain length occupy distinct regions of the mechanical landscape, and the softest, toughest, and most ductile responses arise from different structures, so topology encodes mechanical behavior beyond composition. From the undeformed graph alone and without per-system recalibration, TANGO reproduces the complete deformation path, including entropic elasticity, strain hardening, peak stress, and post-peak softening. Each CGMD curve falls within its predicted $\pm 1\sigma$ band, so the predicted ensemble contains the observed realization.

Figure~\ref{fig:fig2}b resolves prediction error along the normalized deformation path of the held-out test set, and the error profile mirrors the underlying physics. Error stays near zero through the initial elastic regime ($R^{2}{=}0.991$), with median residuals at or below one percent of the ultimate stress, and grows slightly through the nonlinear elastic regime ($R^{2}{=}0.984$). In both regimes, stress arises from the collective entropic resistance of many chains, which self-averages and is effectively deterministic once the topology is fixed \cite{rubinstein2002elasticity}. Accuracy is lowest in the fracture regime ($R^{2}{=}0.854$), where rupture of a few highly loaded strands governs the response. Which strands fail, and when, follows from thermally activated kinetics and weakest-link statistics, so nominally identical topologies can traverse different failure pathways \cite{mulderrig2023statistical}. Recovering over 85\% of the fracture-regime variance nonetheless shows that TANGO captures the dominant deterministic link between topology and failure, while the aleatoric head absorbs much of the remainder (full test-set parity, $R^{2}{=}0.934$, Supplementary Fig.~2). The predicted uncertainty follows the same regime structure, widening 7.5-fold at the stress maximum, with epistemic variance dominating on the approach to the peak and aleatoric variance at and beyond it (Supplementary Fig.~3).

Figure~\ref{fig:fig2}c colors every held-out response by its per-curve mean absolute error (MAE). Errors concentrate tightly, with a median MAE of $0.0015$ (interquartile range (IQR) $[0.0011,\,0.0024]$) in reduced stress units, and the predicted curves preserve the transitions between elastic loading, nonlinear deformation, and failure. The inset shows how the shear modulus $G$, ultimate stress $\sigma_{\mathrm{ult}}$, and work to failure $W$ follow from a predicted curve, where $W$ is the strain energy density absorbed to failure, referred to throughout as toughness (\textit{Methods}, Section~\ref{sec:metrics}).

These derived properties test whether explicit topology is required, since each fits, maximizes, or integrates the predicted curve, amplifying small reconstruction errors. Two topology-agnostic baselines discard connectivity (Fig.~\ref{fig:fig2}d; \textit{Methods}, Section~\ref{sec:baselines}). The feed-forward neural network (FFNN) baseline replaces the message-passing encoder with a feed-forward network on pooled node features, and the structure-to-property (S2P) baseline predicts scalar properties directly from pooled graph descriptors. Although trained only on full constitutive responses, TANGO attains the lowest median absolute percentage error (MdAPE), a scale-free metric, for all three properties. The margin is largest for the shear modulus (TANGO $8.0\%$, FFNN $13.8\%$, S2P $34.1\%$), which depends on crosslink placement, chain connectivity, and entanglement organization that pooled descriptors obscure. For ultimate stress, TANGO more than halves the FFNN error ($7.3\%$ versus $16.6\%$) and stays below S2P ($9.9\%$), indicating topology also informs failure. Work to failure integrates the stochastic post-peak response, yet TANGO still slightly outperforms both baselines ($8.6\%$, $9.3\%$, and $9.4\%$). Parity plots and a comparison of error metrics appear in Supplementary Section~9 and Supplementary Fig.~2.

Beyond predictive accuracy, TANGO reduces the computational cost of predicting a complete stress--strain curve from $\sim300$ CPU core-hours with CGMD to $5.1\times10^{-6}$ CPU core-hours, with GPU inference taking just $7.1\times10^{-3}$~s. This speedup enables high-throughput screening and inverse design of polymer networks based on topology.

% ------------------------------------------------------------
\subsection{The learned embedding organizes polymer networks along physically interpretable axes}\label{sec:representation}
% ------------------------------------------------------------

\begin{figure*}[t]
\centering
\includegraphics[width=\textwidth]{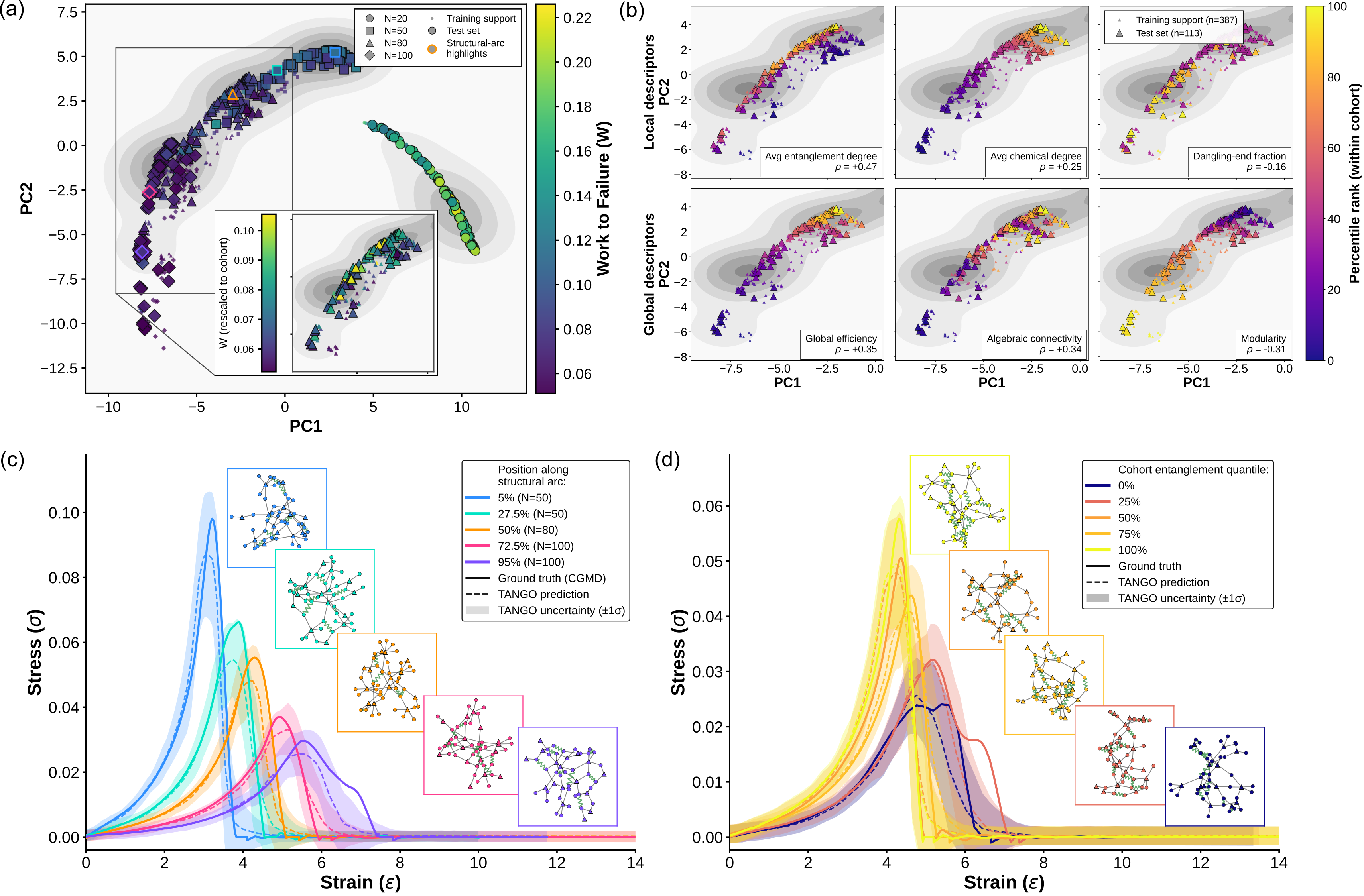}
\caption{\textbf{TANGO's learned embedding is organized along physically interpretable structural and mechanical axes.}
\textbf{(a)} PCA projection of the learned graph embeddings (86.8\% of variance in two components), colored by ground-truth $W$ and marked by chain length.
\textbf{(b)} Within the $N{=}80$ cohort, the projection recovers independent graph-theoretic descriptors at local (entanglement degree, crosslink degree, dangling-end fraction) and global (global efficiency, algebraic connectivity, modularity) scales.
\textbf{(c)} Five pre-specified held-out networks selected along an arc-length coordinate in the full embedding space (\textit{Methods}); curve colors correspond to the highlighted points in panel a.
\textbf{(d)} Within-cohort walk along the entanglement-degree axis. Insets show a representative local subgraph for each selected network, color-matched to its corresponding curve.}
\label{fig:fig3}
\end{figure*}

Predictive accuracy alone does not show that TANGO has learned the topology--mechanics relationship over statistical correlations. Figure~\ref{fig:fig3} tests whether the learned representation is organized by physical structure and whether position within it tracks independently simulated mechanical behavior.

The two leading principal components of the graph embedding, fitted to the training networks with test networks projected into the same coordinates, explain 63.5\% and 23.3\% of its variance (Fig.~\ref{fig:fig3}a). Neighboring networks share similar ground-truth work to failure, producing a smooth gradient across nearly the full observed range of $W$ (2nd--98th percentile, $W=0.0512$--$0.2261$). Only the constitutive prediction objective shapes the embedding, so this gradient is a byproduct of learning the topology-to-mechanics mapping, not an imposed structure.

Networks of different chain lengths occupy distinct regions, as expected. However, $N{=}20$ networks form a disconnected population, whereas $N{=}50$, $80$, and $100$ networks trace one continuous manifold, plausibly because chains well below the entanglement length cannot sustain the same load-bearing entanglement network \cite{kremer1990dynamics,everaers2004rheology}. Toughness decreases with chain length, counter to the expectation that longer, more entangled chains are tougher, but consistent with Lake--Thomas scaling of fracture energy with the density of elastically active strands that emerges from relaxation of the prescribed topologies \cite{lake1967strength}.

The $N{=}80$ cohort, which has the widest embedding spread and roughly two-fold variation in $W$ at fixed chain length (Fig.~\ref{fig:fig3}a, inset), tests whether the embedding captures topology beyond chain length. Local (node-scale) and global (whole-graph) descriptors were ranked by Spearman correlation ($\rho$) with $W$ (\textit{Methods}, Section~\ref{sec:embed_analysis}), and Fig.~\ref{fig:fig3}b projects the three strongest at each scale. Locally, average entanglement degree leads ($\rho=+0.47$), consistent with rubber elasticity, in which the density of load-bearing constraints governs modulus and failure resistance \cite{rubinstein2002elasticity}. Globally, algebraic connectivity and global efficiency correlate positively with toughness, promoting resistance to fragmentation and efficient long-range load transfer, whereas modularity correlates negatively ($\rho=-0.31$) as compartmentalized networks restrict intercommunity connectivity \cite{liu2026nanoconfinement}. The embedding therefore organizes networks along axes of local constraint density and global connectivity.

Figure~\ref{fig:fig3}c traces responses along an arc-length coordinate in the full, unprojected embedding, avoiding projection artifacts. Along five held-out systems sampled across the connected $N{=}50$--$100$ component, peak stress decreases monotonically while ductility, the strain at ultimate tensile strength $\varepsilon_{\mathrm{UTS}}$, increases, as expected when longer strands between constraints trade stiffness for ductility. The CGMD responses match these predictions, reflecting the simulations and not only the model. The inset subgraphs differ visibly in connectivity and entanglement content, so the progression does not arise from near-identical structures.

Figure~\ref{fig:fig3}d repeats this walk within the $N{=}80$ cohort along the entanglement-degree axis. Across the full $N{=}80$ test population, predicted $W$ correlates more strongly with entanglement degree ($\rho=0.83$) than the CGMD values. Entanglement degree thus appears to govern the systematic dependence of toughness on topology, with the remaining scatter likely arising from stochastic fracture at fixed coarse-grained structure \cite{mulderrig2023statistical}, which only replicate simulations of identical topologies could resolve. In the insets, entanglement edges thin visibly from the highest to the lowest quantile, matching the ordering of the responses.

% ------------------------------------------------------------
\subsection{Structural novelty defines out-of-distribution reliability}\label{sec:generalization}
% ------------------------------------------------------------

\begin{figure*}[t]
\centering
\includegraphics[width=\textwidth]{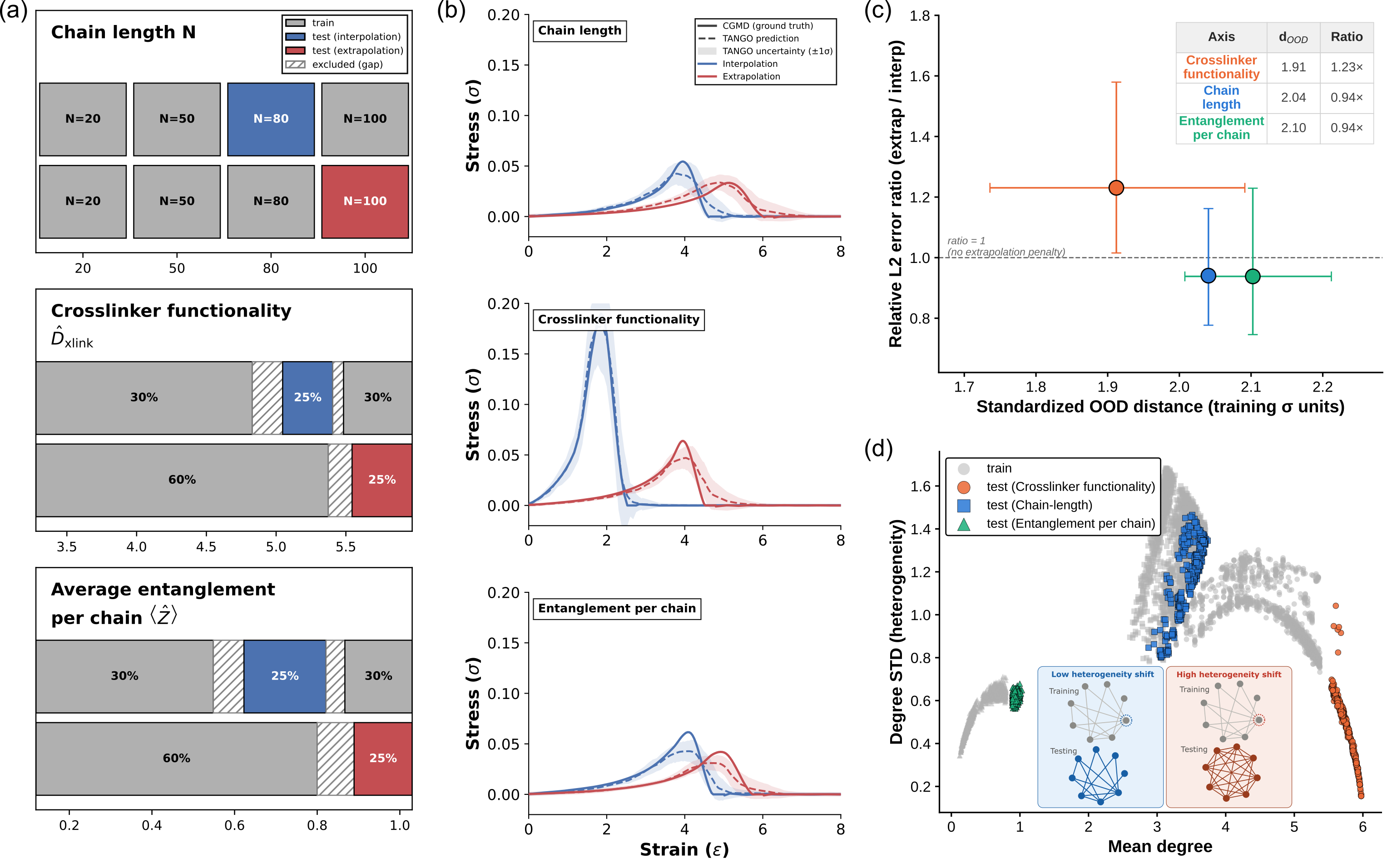}
\caption{\textbf{Out-of-distribution (OOD) performance is set by the structural novelty of the withheld network, not by the magnitude of distribution shift.}
\textbf{(a)} Generalization experiment design. Three topological axes are each partitioned into training (gray), held-out test, and excluded buffer (hatched) regions under interpolation (blue, test interior to training support) and extrapolation (red, test beyond it). Chain length is held out at the cohort level.
\textbf{(b)} Representative predictions per axis, selected as the test network with median stress MAE under each condition.
\textbf{(c)} Extrapolation-to-interpolation relative $L^2$ error ratio (median, error bars = interquartile range across per-system ratios) against standardized train--test distribution shift.
\textbf{(d)} Structural interpretation on the per-graph degree distribution (mean vs. heterogeneity). Insets contrast a heterogeneous held-out network (left) with a homogeneous high-degree one (right); the dashed circle marks a degree-6 junction present in both training and test.}
\label{fig:fig4}
\end{figure*}

A useful constitutive surrogate must also identify the structural regimes beyond which its predictions degrade. Three tests withheld regions of topology space along chain length, average crosslinker functionality, and average entanglement per chain, each with an a priori 25\% held-out fraction separated from training by an excluded buffer zone (Fig.~\ref{fig:fig4}a; \textit{Methods}, Section~\ref{sec:ood_methods}).

Interpolation remained reliable on all three axes, with stress MAEs of $0.0029$--$0.0039$ (Supplementary Fig.~4) comparable to in-distribution performance, and representative predictions preserved the full deformation path (Fig.~\ref{fig:fig4}b, blue). Extrapolation cost was quantified as the ratio of median relative $L^2$ curve error under extrapolation to that under interpolation, so a ratio of $1$ indicates no degradation. Chain length and entanglement density incurred no measurable penalty (ratio $0.94$ for both), even though entanglement showed the largest distribution shift, measured as the standardized distance between test and training means (Fig.~\ref{fig:fig4}c). Only crosslinker functionality carried a clear penalty, with a ratio of $1.23$ and an interquartile range above unity.

Extrapolation cost therefore depends on more than distributional distance. The training set contains both low- and high-degree junctions, but the three axes redistribute them differently. Chain-length and entanglement extrapolation preserve heterogeneous mixtures of junction degrees like those seen in training (Fig.~\ref{fig:fig4}d, left inset). Crosslinker-functionality extrapolation instead drives nearly every junction toward a single high degree (Fig.~\ref{fig:fig4}d, right inset). The model has encountered these high-degree motifs, but not their collective organization into a globally homogeneous, highly connected network. Extrapolation reliability is therefore set by structural novelty, meaning whether the network-level composition of familiar features is itself familiar, and not by whether individual features were observed.

% ------------------------------------------------------------
\subsection{High-throughput forward screening and inverse design of polymer networks with target mechanical response}\label{sec:inverse_design}
% ------------------------------------------------------------

\begin{figure*}[t]
\centering
\includegraphics[width=1.0\textwidth]{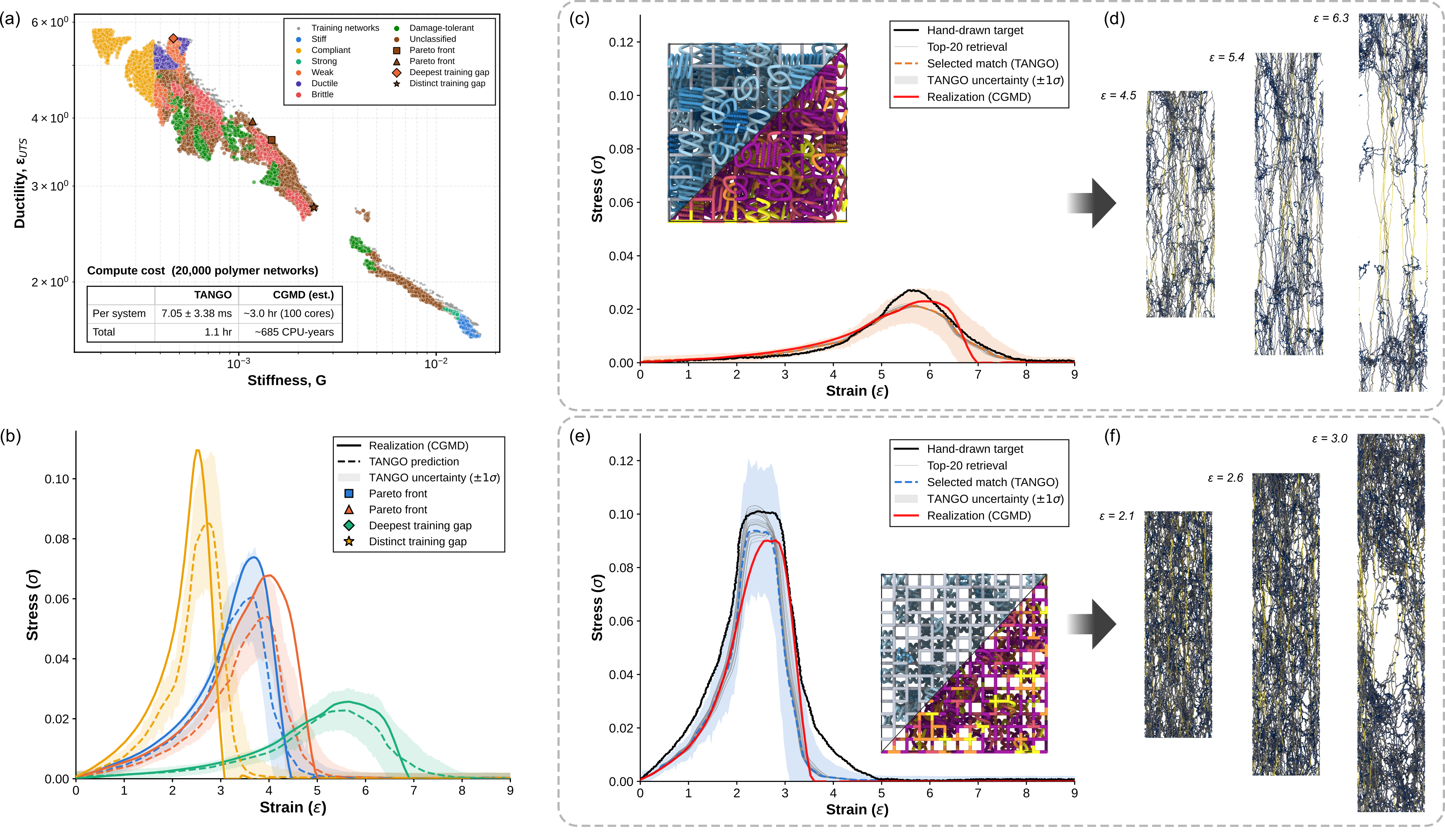}
\caption{\textbf{TANGO turns a prescribed constitutive response into a physical network topology, verified by CGMD.}
\textbf{(a)} Mechanical space of $20{,}000$ candidate topologies screened by TANGO, plotted as ductility $\varepsilon_{\mathrm{UTS}}$ against shear modulus $G$. The inset contrasts the screening cost with the estimated cost of the equivalent CGMD campaign.
\textbf{(b)} CGMD validation of the promoted candidates.
\textbf{(c)} Retrieval against a hand-drawn compliant target (black). The inset shows the initial unrelaxed configuration of the retrieved topology prior to equilibration. Slice color gradients match Fig. \ref{fig:architecture}b.
\textbf{(d)} The retrieved network of panel c deformed to the indicated strains, showing network stretching towards failure.
\textbf{(e,f)} The same procedure applied to a damage-tolerant target.}
\label{fig:fig5}
\end{figure*}

TANGO screened $20{,}000$ candidate network graphs drawn from the same architectural distribution as the training data. The screen required $1.1$~hours, including $T{=}30$ Monte Carlo dropout samples per candidate, compared to an estimated $\sim685$ CPU-years for the equivalent CGMD campaign (Fig.~\ref{fig:fig5}a, inset). Because the conformational descriptors require equilibrated configurations, screening used only the four connectivity features ($\mathbb{I}_{\mathrm{xlinker}}$, $\ell_i$, chemical degree, physical degree), at little cost in accuracy ($R^2 = 0.922$ versus $0.934$, Supplementary Table~1).

The predictions map the accessible mechanical space in $G$ and $\varepsilon_{\mathrm{UTS}}$ (Fig.~\ref{fig:fig5}a). The candidates extend the stiffness-ductility trade-off traced by the $1{,}400$ training networks into previously unmapped territory and sample the shared range at approximately $14\times$ the density. Mechanical archetypes (stiff, compliant, strong, weak, ductile, brittle, and damage-tolerant), each defined by a 90th/10th-percentile cutoff on one stress--strain descriptor, occupy contiguous regions of a single property landscape, with $58.8\%$ of candidates in an unclassified mid-range interior. Four candidates advanced to CGMD validation under pre-specified selection rules (Fig.~\ref{fig:fig5}b; \textit{Methods}, Section~\ref{sec:design_methods}). Two sit on the $G$--$\varepsilon_{\mathrm{UTS}}$ Pareto frontier as the best stiffness-ductility balance points, and two fill gaps in the training data. All four are Pareto-undominated by any single training network on both axes. Predicted and realized responses generally agree, with curve MAEs of $0.0026$ and $0.0044$ for the Pareto picks and $0.0013$ and $0.0059$ for the training-gap picks.

TANGO also turns a desired stress--strain response into a direct query for network structure. A user specifies a target curve and ranks the $20{,}000$-network library by $L^2$ curve distance. Two hand-drawn targets were posed: a compliant response with a gradual transition into load bearing and failure near $\varepsilon = 6$ (Fig.~\ref{fig:fig5}c), and a damage-tolerant response with a pronounced plateau at the ultimate stress (Fig.~\ref{fig:fig5}e). The top retrievals lie at the $75.7$th and $99.6$th percentile of the training set's nearest-neighbor distance distribution, so retrieval surfaces mechanically atypical topologies. The top 20 candidates per target lie within $10\%$ of one another in $L^2$ distance, so a family of distinct topologies populates each target. The five top-ranked candidates per target were validated by CGMD, and Fig.~\ref{fig:fig5}c--f shows the closest match for each. For the compliant target (curve MAE $=0.0011$), predicted peak stress and $\varepsilon_{\mathrm{UTS}}$ differ from simulation by $7.8\%$ and $4.5\%$, and the network forms a diffuse neck bridged by sparse, nearly fully extended strands (Fig.~\ref{fig:fig5}d). For the damage-tolerant target (curve MAE $=0.0026$), peak stress agrees within $4.0\%$, though predicted $\varepsilon_{\mathrm{UTS}}$ undershoots by $14.2\%$, and a single localized cavity forms in an otherwise dense, continuous network that retains distributed load paths (Fig.~\ref{fig:fig5}f). In both cases, retrieval matches a hand-drawn curve to a physical network with no optimization in property space.

% ============================================================
\section{Discussion}\label{sec:discussion}
% ============================================================

TANGO predicts the full nonlinear constitutive response of a disordered polymer network, from elastic loading through strain stiffening to fracture, from its undeformed topology alone (Fig.~\ref{fig:fig2}). Without supervision of its own, the learned representation organizes networks by local constraint density and global connectivity (Fig.~\ref{fig:fig3}), so the operator captures structural organization rather than correlations with composition.

A key advantage of this formulation is that the response itself becomes the design query. A target stress--strain curve is posed directly and matched against a screened library by curve distance, returning a physical network whose simulated behavior reproduces the request (Fig.~\ref{fig:fig5}c-f). Conventional design compresses the desired behavior into scalar objectives and weights before optimization can begin, whereas retrieval removes that step. The workflow resembles sequence and structure search in molecular biology \cite{van2024fast,altschul1990basic}, where a query is matched against a database of realized entities. It also returns families of distinct topologies for a single target, unlike optimization methods that converge to one solution.

The reliability analysis defines where this workflow can be trusted. Extrapolation cost tracks the structural novelty of the target network, not its distance from training in feature space. Chain length and entanglement density extrapolate at no measurable cost, while crosslinker functionality carries the only penalty (Fig.~\ref{fig:fig4}c). Functionality is also the one axis that drives the junction-degree distribution toward a global homogeneity never seen in training (Fig.~\ref{fig:fig4}d). Because degree composition follows from connectivity alone, any candidate can be checked against this condition before its response is predicted. However, staying inside the training architecture does not limit the mechanical outcome. All four validated candidates are Pareto-undominated by any single training network in shear modulus and ductility (Fig.~\ref{fig:fig5}a,b), so novelty enters through the response and not the network structure. 

Training used uniaxial tension in periodic cells of fixed size at a single temperature and strain rate, so TANGO represents one response function, not a general three-dimensional constitutive law. Multiaxial training, or learning a strain-energy functional from which stress follows by differentiation, would build in frame indifference and thermodynamic consistency \cite{klein2022polyconvex}. Such an operator could then serve as a constitutive subroutine inside finite-element solvers, with graph embeddings cached at each material point, carrying network topology into continuum mechanics without homogenizing the material \cite{vlassis2020geometric,mozaffar2019deep}. The node representation also includes conformational descriptors that require an equilibrated configuration, which restricts pre-simulation deployment to the connectivity-only feature subset, a constraint the screening model already meets at a quantified accuracy cost. Within the present protocol, accuracy is lowest in the fracture regime ($R^{2}=0.854$), where stochastic rupture limits what any deterministic mapping from topology can capture. Replicate simulations of identical topologies would separate this irreducible variability from model error. Finally, generative or evolutionary topology proposal would extend design beyond a fixed library \cite{bastek2023inverse,deng2022inverse,kumar2020inverse}, with Fig.~\ref{fig:fig4} indicating when such proposals need targeted validation.

These extensions are not specific to polymer networks. The central premise, that mechanics emerges from a disordered network of load-bearing constituents, holds for fibrous biological tissues, colloidal gels, and architected lattices \cite{storm2005nonlinear,indurkar2022predicting}, and dynamic covalent and vitrimeric networks could use similar frameworks once the graph is made time-dependent \cite{montarnal2011silica}. In each case, the material-specific physics enters through the graph, through which constituents carry load and how they are connected, while the operator that maps topology to mechanical response stays the same. Network structure has long been expensive to evaluate and hard to describe. TANGO makes its mechanical consequences predictable, so topology can be treated not simply as an outcome of synthesis but as a design variable. Ultimately, this work points toward a more direct approach to materials design, one that starts from a desired mechanical response and uses learned physical relationships to identify the molecular architectures that can achieve it.

% =========================================================================
% METHODS / MODEL SECTION
% =========================================================================

\section{Methods}\label{sec:methods}

The subsections below follow the order in which the corresponding results appear. Extended simulation protocols, the complete architecture and training configuration, the ablation and hyperparameter sensitivity studies, baseline implementation details, and the rationale behind individual design choices are provided in the Supplementary Information.

% -------------------------------------------------------------------------
\subsection{Polymer network dataset generation}\label{sec:dataset}
% -------------------------------------------------------------------------

Networks were modeled with the Kremer--Grest bead-spring model \cite{kremer1990dynamics} and constructed with \textsc{TOPON} \cite{topon_preprint,topon_zenodo}, which assembles each network as a connectivity graph before assigning any coordinates. Crosslinker junctions were placed on a periodic simple-cubic lattice, and a subset of lattice bonds was retained to serve as polymer strands. The strand count was fixed first at each chain length, so that the total bead count remained comparable across the dataset, and the number of lattice sites was then chosen so that the mean junction functionality fell within a prescribed band. Because networks with similar degree distributions can differ in how their junctions are wired together, connectivity patterns vary independently of the degree statistics. Each retained lattice bond was populated with a chain of $N$ beads terminated by the two junction beads it connects. Physical entanglements were then introduced as pairwise topological constraints between neighboring strands, with the mean entanglement density drawn per network from a chain-length-dependent band and the constraints distributed either homogeneously through the simulation cell or with deliberate spatial heterogeneity. This procedure yielded 2,000 networks, 500 at each chain length, containing between $6.4\times10^{4}$ and $1.1\times10^{5}$ beads. A separate library of 20,000 network graphs was generated with the same procedure for high-throughput screening and inverse design. These candidates were constructed as topologies only and were not simulated, so their mechanical responses were predicted, and candidates promoted to validation were built and simulated under the protocol identical to that used for the training set.

Excluded-volume interactions between all bead pairs were modeled with a purely repulsive Weeks--Chandler--Andersen (WCA) potential, obtained by truncating and shifting the Lennard--Jones potential at its minimum, $r_c = 2^{1/6}\sigma$, with $\sigma = \epsilon = 1$ in reduced units. Covalent connectivity along the polymer backbones was described by a FENE bond ($K = 30$, $R_0 = 1.5$) following a staged energy minimization, and crosslinker beads were assigned a distinct atom type for identification during post-processing while retaining the mass and nonbonded parameters of all other beads. Each configuration was subsequently annealed under anisotropic NPT dynamics and equilibrated at $T = 1.0$ and zero pressure for $20{,}000\,\tau$. Because the nonbonded interactions are purely repulsive, the network has no fixed equilibrium reference state, so relaxation was assessed by stationarity in time. A network was considered equilibrated once the diagonal components of the pressure tensor stabilized around zero with no systematic drift and the chain conformational statistics remained constant between successive late checkpoints. The staged minimization, the soft-potential ramp, and the full annealing schedule are specified in Supplementary Section~1.

Before loading, the FENE potential was replaced by a quartic bond potential that permits realistic bond scission under mechanical deformation \cite{hagita2024critical}, with coefficients $K = 101.58$, $B_1 = 1.94$, $B_2 = -0.92$, $R_c = 1.47$, and $U_0 = 43.96$ in reduced Lennard--Jones units, where the critical bond length $R_c$ sets the strand extension beyond which a bond ruptures. Nonbonded interactions were retained at full strength between bonded neighbors so that ruptured chain ends preserve excluded-volume repulsion, and each network was briefly re-equilibrated at $T = 1.0$ and zero pressure to accommodate the quartic bonds. Uniaxial tensile deformation was then applied along $z$ at $T = 1.0$ and a constant engineering strain rate $\dot{\varepsilon} = 1\times10^{-3}\,\tau^{-1}$, with the transverse dimensions held fixed so that the cross-sectional area remained constant. The engineering stress--strain response was recorded to fracture at strain intervals of $0.001$ and smoothed with a Savitzky--Golay filter, which suppresses high-frequency thermal fluctuations while preserving the elastic-loading, peak-stress, and post-fracture features of the response.

% -------------------------------------------------------------------------
\subsection{Graph representation of polymer networks}\label{sec:graph_rep}
% -------------------------------------------------------------------------

Each polymer network is represented as an undirected graph $\mathcal{G} = (\mathcal{V}, \mathcal{E})$, in which every node $v_i \in \mathcal{V}$ corresponds to a molecular constituent, either a polymer chain or a crosslinker, and every edge $e_{ij} \in \mathcal{E}$ to either a chemical crosslink or a physical entanglement between two constituents. This coarse-graining preserves the connectivity skeleton that transmits mechanical load while abstracting away the bead-level degrees of freedom, so the resulting graph is much smaller than the underlying particle system. Physical entanglements are identified from the CGMD trajectories by primitive-path analysis \cite{kroger2023z1+}.

Placing strands on nodes departs from network-based formulations such as spring-network and slip-spring models, which place strands on the edges between junction nodes \cite{likhtman2005single,you2024model}. That assignment creates two difficulties. The load-bearing constituent enters as a connection carrying fixed attributes, so message passing cannot refine its conformational state, and entanglements require auxiliary slip-link constructs because they are not junctions. Assigning chains to nodes removes both difficulties. The conformational state of each strand resides on the primary object that the network updates and pools, and crosslinks and entanglements reduce to two edge types over one node population, unifying heterogeneous molecular interactions under a single message-passing scheme. The entanglements identified here are topologically trapped and cannot relax by chain-end retraction, so they carry load throughout the response. Although entanglement density is prescribed during network generation, the resulting spatial distribution and connectivity statistics remain consistent with those expected for physically entangled polymer networks.

Each node carries a feature vector selected at training time from a nested family of feature sets. The production configuration uses the seven-dimensional $E(3)$-invariant subset
\begin{equation}
\mathbf{x}_i = \bigl[\,\mathbb{I}_{\mathrm{xlinker},i},\; \ell_i,\; \ell_{c,i},\; R_{g,i},\; k^{\mathrm{chem}}_i,\; k^{\mathrm{phys}}_i,\; \lambda_i\,\bigr]^{\!\top} \in \mathbb{R}^{7},
\label{eq:node_feat}
\end{equation}
where $\mathbb{I}_{\mathrm{xlinker},i} \in \{0,1\}$ identifies crosslinker nodes, $\ell_i$ is the chain length in Kremer--Grest beads, $\ell_{c,i}$ is the contour length, $R_{g,i}$ is the radius of gyration, $k^{\mathrm{chem}}_i$ and $k^{\mathrm{phys}}_i$ are the chemical-crosslink and physical-entanglement degrees, and $\lambda_i$ is the fractional extension of the constituent in the undeformed network. Each edge carries a scalar label $e_{ij} \in \{0,1\}$ distinguishing chemical bonds from physical entanglements. All seven node features are rotation- and translation-invariant, so the resulting graph embedding is itself $E(3)$ invariant, and an ablation that appends absolute center-of-mass coordinates yields no improvement over the invariant baseline (Supplementary Table~1). Node features, edge labels, strains, and stresses are standardized by $z$-score normalization with statistics computed over the unique training graphs only (Supplementary Section~3), and predictions are unnormalized before any physical-unit metric is reported.

% -------------------------------------------------------------------------
\subsection{TANGO architecture}\label{sec:architecture}
% -------------------------------------------------------------------------

TANGO learns the mapping $\mathcal{G}_\theta : (\mathcal{G}_0, \varepsilon) \mapsto p(\sigma \mid \mathcal{G}_0, \varepsilon)$ from an undeformed network graph $\mathcal{G}_0$ and an applied uniaxial strain $\varepsilon$ to a probabilistic prediction of the engineering stress $\sigma$. The model has three components, namely a graph encoder that propagates connectivity information by attention-based message passing, a strain encoder that lifts the scalar strain to a high-dimensional feature, and a heteroscedastic decoder with two output heads that predicts the conditional mean and aleatoric variance of the stress. The formulation is a neural operator in two senses. Strain dependence enters as a continuous input and not as a fixed-grid output, so a trained model is queried at arbitrary strain without retraining or interpolation between fixed nodes. The domain of the operator is also the irregular, combinatorial space of disordered network graphs, not a regular spatial discretization \cite{li2020fourier,kovachki2023neural}. The complete layer-by-layer configuration and all training hyperparameters are listed in Supplementary Table~2, and the rationale for the individual architectural choices is given in Supplementary Section~6. The production setting was selected from a controlled sweep over learning rate, hidden width, message-passing depth, attention-head count, and batch size, in which each run varies a single hyperparameter from a fixed baseline (Supplementary Section~7, Supplementary Table~3).

\paragraph{Graph encoder.} The encoder consists of $L = 3$ stacked graph attention layers \cite{velivckovic2017graph} with $H = 2$ heads per layer and a hidden width of $d_g = 64$, initialized with the standardized node features, $\mathbf{h}_i^{(0)} = \tilde{\mathbf{x}}_i$. The edge label is lifted to a $16$-dimensional embedding $\boldsymbol{\phi}(e_{ij})$ by a single linear layer with ReLU activation and dropout, which conditions the attention mechanism so that chemical crosslinks and physical entanglements can contribute differently to load transfer. Within layer $\ell$, head $h$ weights each neighbor $j$ in the one-hop neighborhood $\mathcal{N}(i)$ from the node states and the edge embedding,

\begin{equation}
\alpha_{ij}^{(\ell,h)} =\frac{\exp\left(\mathrm{LeakyReLU}\left(\mathbf{a}^{(\ell,h)\top}\left[\mathbf{W}^{(\ell,h)} \mathbf{h}_i^{(\ell-1)} \,\Vert\,\mathbf{W}^{(\ell,h)} \mathbf{h}_j^{(\ell-1)} \,\Vert\,\boldsymbol{\phi}(e_{ij})\right]\right)\right)}{\sum_{k \in \mathcal{N}(i)}\exp\left(\mathrm{LeakyReLU}\left(\mathbf{a}^{(\ell,h)\top}\left[\mathbf{W}^{(\ell,h)} \mathbf{h}_i^{(\ell-1)} \,\Vert\,\mathbf{W}^{(\ell,h)} \mathbf{h}_k^{(\ell-1)} \,\Vert\,\boldsymbol{\phi}(e_{ik})\right]\right)\right)}
\label{eq:attention}
\end{equation}

where $\Vert$ denotes concatenation, and the head outputs are averaged to preserve the layer width,

\begin{equation}
\mathbf{h}_i^{(\ell),\mathrm{agg}} \;=\; \frac{1}{H} \sum_{h=1}^{H} \sum_{j\in \mathcal{N}(i)} \alpha_{ij}^{(\ell,h)} \,\mathbf{W}^{(\ell,h)} \mathbf{h}_j^{(\ell-1)}.
\label{eq:multihead}
\end{equation}

Layer normalization, a ReLU non-linearity, and feature dropout ($p = 0.1$) are applied after aggregation, in that order, and for $\ell > 1$ a residual connection is added so that each layer refines the representation with information from longer paths through the network without overwriting the shorter-range context established by earlier layers.

\paragraph{Pooling and strain encoding.} The refined node states are aggregated into a graph-level embedding by global mean pooling,
\begin{equation}
\mathbf{g} \;=\; \frac{1}{|\mathcal{V}|}\sum_{i}\mathbf{h}_i^{(L)} \;\in\; \mathbb{R}^{d_g},
\label{eq:graph_emb}
\end{equation}
which is permutation-invariant and produces a fixed-dimensional network summary. During training only, the embedding is regularized by element-wise dropout and additive Gaussian noise, discouraging the decoder from overfitting to individual graph identities. In parallel, the applied strain is mapped to a $32$-dimensional embedding $\mathbf{s} = f_{\mathrm{strain}}(\varepsilon)$ by a three-layer feedforward network of widths $1\!\rightarrow\!64\!\rightarrow\!64\!\rightarrow\!32$, which allows the decoder to express the strongly nonlinear response as a smooth function of $\mathbf{s}$.

\paragraph{Heteroscedastic stress decoder.} The two embeddings are concatenated and passed through a shared decoder trunk $f_{\mathrm{trunk}} : \mathbb{R}^{d_g+32} \rightarrow \mathbb{R}^{32}$, followed by two parallel linear heads that predict the conditional mean and log-variance of the stress, following the standard mean--variance estimation framework for probabilistic regression \cite{nix1994estimating,kendall2017uncertainties},
\begin{align}
\mathbf{z} &\;=\; f_{\mathrm{trunk}}\!\bigl([\mathbf{g} \,\Vert\, \mathbf{s}]\bigr) \in \mathbb{R}^{32}, \label{eq:trunk}\\
\hat{\mu}(\mathcal{G}_0, \varepsilon) &\;=\; \mathbf{w}_\mu^\top \mathbf{z} + b_\mu, \label{eq:mu_head}\\
\log\hat{\sigma}^{2}(\mathcal{G}_0, \varepsilon) &\;=\; \mathrm{clip}\!\bigl(\mathbf{w}_v^\top \mathbf{z} + b_v,\;-6,\;+6\bigr), \label{eq:logvar_head}
\end{align}
so that the model parameterizes a Gaussian conditional distribution over stress,
\begin{equation}
p(\sigma \mid \mathcal{G}_0, \varepsilon) \;=\; \mathcal{N}\!\bigl(\sigma;\; \hat{\mu}(\mathcal{G}_0, \varepsilon),\; \hat{\sigma}^{2}(\mathcal{G}_0, \varepsilon)\bigr).
\label{eq:cond_dist}
\end{equation}

The predicted variance captures the strain-dependent aleatoric uncertainty arising from the intrinsic stochasticity of the underlying CGMD trajectories \cite{der2009aleatory,kendall2017uncertainties}, which is largest in the fracture regime and smallest in the elastic regime. Predicting the log-variance guarantees positivity and improves numerical stability \cite{nix1994estimating,seitzer2022pitfalls,skafte2019reliable}, while the clip bounds the predictive precision at both extremes. The lower bound is active wherever the predicted stress approaches zero, so the reported aleatoric standard deviation is an upper bound on the intrinsic noise at those strains (Supplementary Section~10). Because the graph embedding depends only on $\mathcal{G}_0$, it is computed once per network and broadcast across an arbitrary set of query strains, so a curve of $S$ strain points costs one graph encoding plus $S$ shallow decoder passes.

% -------------------------------------------------------------------------
\subsection{Training procedure}\label{sec:training}
% -------------------------------------------------------------------------

TANGO is trained by maximum likelihood under the heteroscedastic Gaussian model of equation~\eqref{eq:cond_dist}, equivalent to minimizing the Gaussian negative log-likelihood \cite{nix1994estimating,kendall2017uncertainties},
\begin{equation}
\mathcal{L}(\theta) \;=\; \frac{1}{|\mathcal{B}|} \sum_{(\mathcal{G}_0,\varepsilon,\sigma)\in\mathcal{B}} \frac{1}{2} \left[ \frac{(\sigma-\hat{\mu})^2}{\hat{\sigma}^2} + \log \hat{\sigma}^2 \right],
\label{eq:nll}
\end{equation}
where $\mathcal{B}$ is a mini-batch of $(\mathcal{G}_0,\varepsilon,\sigma)$ tuples. The first term penalizes prediction error relative to the predicted uncertainty, so samples from intrinsically stochastic regimes are automatically downweighted, while the second term prevents collapse toward unrealistically small uncertainties. The loss is computed in standardized stress units, and all reported metrics are converted back to physical units after denormalization.

Parameters are optimized with AdamW \cite{loshchilov2017decoupled} at a base learning rate of $1\times10^{-4}$ and decoupled weight decay $1\times10^{-5}$, under a cosine-annealing schedule with warm restarts \cite{loshchilov2017sgdr} every $30$ epochs and a floor of $1\times10^{-6}$. Training uses mini-batches of $32$ samples, global gradient clipping to unit norm \cite{pascanu2013difficulty}, and mixed-precision acceleration with dynamic loss scaling \cite{micikevicius2018mixed}. Early stopping monitors the validation loss with a patience of $100$ epochs, within a maximum budget of $5000$ epochs, and all random seeds are fixed for reproducibility. The dataset is split at the network-topology level, partitioning unique network identifiers $70/10/20$ into train, validation, and test sets without stratification by chain length or generation protocol, so that every (graph, strain, stress) tuple in the validation and test sets originates from a network never seen during training. TANGO is implemented in PyTorch~2.0 with PyTorch Geometric~2.3 \cite{fey2019fast}, and a typical run converges in about one wall-clock hour on a single NVIDIA RTX~A6000 GPU.

% -------------------------------------------------------------------------
\subsection{Uncertainty quantification}\label{sec:uq}
% -------------------------------------------------------------------------

The aleatoric uncertainty $\sigma_{\mathrm{ale}}(\varepsilon)$ is read directly from the variance head of equation~\eqref{eq:logvar_head}. Epistemic uncertainty is estimated separately by Monte Carlo dropout \cite{gal2016dropout}, in which dropout layers remain active at inference to approximate Bayesian model averaging. For each query, $T = 30$ stochastic forward passes are evaluated and the variance of the predicted means across passes is taken as the epistemic variance,
\begin{equation}
\sigma_{\mathrm{epi}}^{2}(\varepsilon) \;=\; \frac{1}{T-1} \sum_{t=1}^{T} \bigl( \hat{\mu}^{(t)}(\mathcal{G}_0,\varepsilon) - \bar{\mu}(\mathcal{G}_0,\varepsilon) \bigr)^2,
\label{eq:mcdropout}
\end{equation}
where $\bar{\mu}$ is the Monte Carlo mean prediction. Treating the two contributions as independent, the total predictive uncertainty is $\sigma_{\mathrm{tot}} = (\sigma_{\mathrm{ale}}^{2} + \sigma_{\mathrm{epi}}^{2})^{1/2}$, and the strain-resolved decomposition for a representative held-out network is reported in Supplementary Section~10 and Supplementary Fig.~3.

% -------------------------------------------------------------------------
\subsection{Baseline models}\label{sec:baselines}
% -------------------------------------------------------------------------

Two topology-agnostic baselines isolate the contribution of explicit connectivity encoding. Both consume the same seven $E(3)$-invariant node features as TANGO, statistically pooled over the network, and receive no edge information, adjacency, or message passing. The feed-forward stress predictor (FFNN) replaces the graph encoder and pooling with a residual feed-forward trunk and retains TANGO's strain encoder, decoder trunk, and heteroscedastic output heads, so it predicts full stress--strain curves without access to graph structure. The structure-to-property predictor (S2P) instead regresses the shear modulus, ultimate tensile strength, and work to failure directly from the pooled descriptor through three independent heads, and is therefore not a curve predictor but a strong scalar-property reference free to specialize to each property in isolation. Both baselines are trained with the same optimizer, schedule, gradient clipping, mixed-precision setting, dataset split, and random seed as TANGO, so performance differences reflect the value of message passing over graph structure. Layer widths and regularization settings are listed in Supplementary Section~8.

% -------------------------------------------------------------------------
\subsection{Evaluation metrics and property extraction}\label{sec:metrics}
% -------------------------------------------------------------------------

All metrics are reported in physical (denormalized) stress units. Pointwise prediction quality is summarized by the root-mean-squared error (RMSE), the mean absolute error (MAE), and the coefficient of determination $R^{2}$, computed over all (graph, strain) test pairs, and additionally resolved into the initial elastic, nonlinear elastic, and fracture regimes.

Curve-level mechanical properties are extracted post hoc from the predicted mean curve $\hat{\mu}(\varepsilon)$. The ultimate tensile strength is $\max(\hat{\mu}(\varepsilon))$, and the work to failure is the trapezoidal integral of $\hat{\mu}(\varepsilon)$. The shear modulus $G$ is obtained by nonlinear least-squares fitting of the Gent hyperelastic model, $\sigma = G(\lambda^2 - \lambda^{-1})\,J_m/(J_m - (I_1-3))$ with $\lambda = 1+\varepsilon$, to the loading branch up to the ultimate tensile strength. Because the transverse dimensions are held fixed during loading to promote fracture, the deformation is confined uniaxial extension, so the Gent form serves as a compact fitting function and carries no constitutive claim. All three descriptors are further measured at the fixed cell size, temperature, and engineering strain rate of the loading protocol. Because thermally activated bond rupture is rate-dependent and the work to failure is a volumetric energy density in a periodic cell of finite size, the reported quantities are protocol-consistent measures comparable across identically loaded networks.

% -------------------------------------------------------------------------
\subsection{Analysis of the learned representation}\label{sec:embed_analysis}
% -------------------------------------------------------------------------

Graph embeddings were extracted from the trained model in deterministic inference mode, and principal component analysis was fitted to the training embeddings alone so that held-out networks are projected into a fixed coordinate system. Topological descriptors at the node-averaged and whole-graph scale, drawn from a pool curated in advance to minimize mutual redundancy, were ranked by Spearman correlation with the ground-truth work to failure within the $N = 80$ cohort. Constitutive walks follow an arc-length coordinate on a nearest-neighbor graph built in the full, unprojected embedding. Descriptor rankings, sign predictions, cohort choice, and the sampled systems were fixed before any response was inspected (Supplementary Section~11).

% -------------------------------------------------------------------------
\subsection{Generalization experiments}\label{sec:ood_methods}
% -------------------------------------------------------------------------

Three experiments withheld regions of topology space along chain length, average crosslinker functionality, and average entanglement per chain. Each axis was partitioned a priori into a training region, a held-out test region covering $25\%$ of the axis, and an excluded buffer zone separating the two, with the test region interior to the training support under interpolation and beyond it under extrapolation. A separate model was trained for each split under the protocol of Section~\ref{sec:training}. Extrapolation cost is reported as a ratio of relative errors, so that differences in curve magnitude between splits do not enter the comparison. The relative $L^2$ error of each test system over the complete stress--strain curve is $e_i = \lVert \hat{\sigma}_i - \sigma_i \rVert_2 / \lVert \sigma_i \rVert_2$, and the reported penalty is the median $e_i$ of the extrapolation set divided by that of the interpolation set, so a ratio of unity indicates no degradation beyond interpolation-level error. Split definitions, the distribution-shift measure, and the junction-degree analysis of Fig.~\ref{fig:fig4}d are specified in Supplementary Section~12.

% -------------------------------------------------------------------------
\subsection{High-throughput screening and inverse design}\label{sec:design_methods}
% -------------------------------------------------------------------------

The $20{,}000$-candidate library was screened with the connectivity-only feature subset, comprising the four node features obtainable without an equilibrated configuration, because the three conformational descriptors of equation~\eqref{eq:node_feat} require the simulation that the surrogate is intended to replace, at an accuracy cost quantified in Supplementary Table~1. Each candidate was evaluated with $T = 30$ Monte Carlo dropout passes, and archetype labels were assigned by fixed $90$th and $10$th percentile cutoffs on single stress--strain descriptors. Candidates promoted to CGMD validation were selected under set rules, restricting eligibility to the three most confident quartiles of the library by mean epistemic uncertainty and then taking two points from the $G$--$\varepsilon_{\mathrm{UTS}}$ Pareto frontier and two training-gap picks ranked by the normalized nearest-neighbor distance $d_{\mathrm{nn}}$ to the training set. Retrieval instead scores every candidate by the $L^2$ distance between its predicted mean curve and a prescribed target, promoting the five top-ranked candidates per target. All validation simulations follow the generation, relaxation, and loading protocol of Section~\ref{sec:dataset} without modification, and the complete selection and retrieval rules are given in Supplementary Section~13.

\backmatter

\bmhead{Data availability}
The CGMD network graphs, stress--strain curves, and the $20{,}000$-candidate screening library are deposited in Zenodo at \url{https://doi.org/10.5281/zenodo.23634159} \cite{tango_zenodo}.

\bmhead{Code availability}
The TANGO implementation, trained checkpoints, and baseline models (FFNN, S2P) are publicly available at \url{https://github.com/keten-group/TANGO}.

\bmhead{Acknowledgements}
A supercomputing grant from the Quest High-Performance Computing System at Northwestern University is acknowledged.

\bmhead{Funding}
A.M. and S.K. disclose support for the research of this work from the National Science Foundation [DMR-2226081]. A.B.Y. and S.K. disclose support for the research of this work from Dow Chemical Company [AWD00002571] through the collaborative UPI program. A.M. discloses support from the International Institute for Nanotechnology at Northwestern University.

\bmhead{Author contributions}
A.M. developed the computational framework, performed the simulations, analyzed the data, and wrote the manuscript. A.B.Y. generated the initial polymer network topologies. S.K. supervised the project, secured funding, and provided overall direction. All authors reviewed and approved the final manuscript.

\bmhead{Competing interests}
The authors declare no competing interests.

\bmhead{Supplementary information}
Extended simulation protocol, dataset composition, graph construction and feature normalization, ablation study, model and training configuration, rationale for architectural choices, hyperparameter sensitivity study, baseline implementations, parity analysis, strain-resolved predictive uncertainty, learned-representation analysis, generalization experiment design, and screening, selection, and retrieval protocols (PDF).

\bibliography{sn-bibliography}

\end{document}

\title[Supplementary Information: TANGO for Polymer Network Constitutive Laws]{Supplementary Information for: Topology-Aware Neural Graph Operator (TANGO): Learning the topology–mechanics map of disordered polymer networks}

%%=============================================================%%
%% AUTHOR LIST -- must match MAIN.tex before submission
%%=============================================================%%
\author[1]{\fnm{Arman} \sur{Moussavi}}\email{armanmoussavi2027@u.northwestern.edu}

\author[2]{\fnm{Ahmet Burak} \sur{Yildirim}}\email{AhmetYildirim2028@u.northwestern.edu}

\author*[1,2]{\fnm{Sinan} \sur{Keten}}\email{s-keten@northwestern.edu}

\affil*[1]{\orgdiv{Department of Civil and Environmental Engineering}, \orgname{Northwestern University}, \orgaddress{\city{Evanston}, \postcode{60201}, \state{IL}, \country{USA}}}

\affil*[2]{\orgdiv{Department of Mechanical Engineering}, \orgname{Northwestern University}, \orgaddress{\city{Evanston}, \postcode{60201}, \state{IL}, \country{USA}}}

\maketitle

% ============================================================
% SUPPLEMENTARY INFORMATION
% ============================================================

\setcounter{section}{0}
\setcounter{figure}{0}
\renewcommand{\figurename}{Supplementary Figure}
\renewcommand{\thefigure}{\arabic{figure}}
\setcounter{table}{0}
\renewcommand{\tablename}{Supplementary Table}
\renewcommand{\thetable}{\arabic{table}}
\setcounter{equation}{0}
\renewcommand{\theequation}{S\arabic{equation}}

This document collects the protocols, configurations, ablations, and diagnostics that support the Methods of the main text. Supplementary Sections follow the order of the corresponding Methods subsections.

% ------------------------------------------------------------
\section{Extended coarse-grained simulation protocol}\label{sec:si_simulation}
% ------------------------------------------------------------

This section specifies the minimization, annealing, and equilibration stages summarized in the Methods section on polymer network dataset generation. All quantities are in reduced Lennard--Jones units, in which the bead diameter, interaction energy, and mass are unity.

\paragraph{Bond styles during preparation.} Covalent connectivity along the polymer backbones was initially regularized with a harmonic bond potential ($K = 466.1$, $r_0 = 0.97$) during energy minimization and during the subsequent ramping of the nonbonded interactions, and was replaced by the conventional FENE bond ($K = 30$, $R_0 = 1.5$, $\epsilon = \sigma = 1$) once the excluded-volume interactions had reached full strength. The stiff harmonic bond prevents chain crossing while the network is still relaxing from its initial lattice arrangement, a stage at which the FENE divergence at $R_0$ would otherwise cause instabilities.

\paragraph{Staged energy minimization.} To remove unfavorable initial contacts and relax the network topology, the nonbonded interactions were first replaced by a soft repulsive potential whose strength was increased gradually while positional constraints on the network were progressively released. The system was then minimized with harmonic bonds under the soft potential, after which the Weeks--Chandler--Andersen (WCA) interactions were introduced and ramped continuously from a weak initial value to their full strength under constrained dynamics.

\paragraph{Annealing schedule.} Following minimization, each system was annealed under anisotropic NPT dynamics with a timestep $\Delta t = 0.002$. The temperature was ramped from a low initial value to $T = 1.5$ over $200\,\tau$, held at $T = 1.5$ for $2000\,\tau$, cooled to an intermediate $T = 1.25$ over $2000\,\tau$, held at $T = 1.25$ for $2000\,\tau$, and finally cooled to the target $T = 1.0$ over $2000\,\tau$, for a total annealing time of $8200\,\tau$. Except for the brief initial warm-up ramp, which targeted a finite pressure, all stages were performed at zero pressure so that the periodic simulation cell could relax anisotropically. The configurations were then equilibrated at $T = 1.0$ and zero pressure for $20{,}000\,\tau$ before mechanical loading, with the FENE potential describing the polymer bonds and the WCA potential governing excluded-volume interactions.

\paragraph{Equilibration criterion.} This protocol relaxes each network toward a mechanically stable, topologically constrained configuration while preserving its prescribed connectivity. Because the nonbonded interactions are purely repulsive, the network has no fixed equilibrium reference state. As the WCA excluded-volume interactions push the strands apart, the network swells until the entropic elasticity of the crosslinked strands balances this expansion. Relaxation was therefore judged by stationarity in time instead of comparison to ideal-chain statistics, which are not expected to hold for a finitely swollen, topologically constrained network. A network was considered equilibrated once the diagonal components of the pressure tensor stabilized around zero with no systematic drift, indicating that swelling had ceased, and the chain conformational statistics, including the mean-square internal distance and the radius of gyration, were confirmed to remain constant between successive checkpoints late in the equilibration run.

% ------------------------------------------------------------
\section{Architectural and mechanical composition of the dataset}\label{sec:si_dataset_stats}
% ------------------------------------------------------------

\begin{figure*}[t]
\centering
\includegraphics[width=\textwidth]{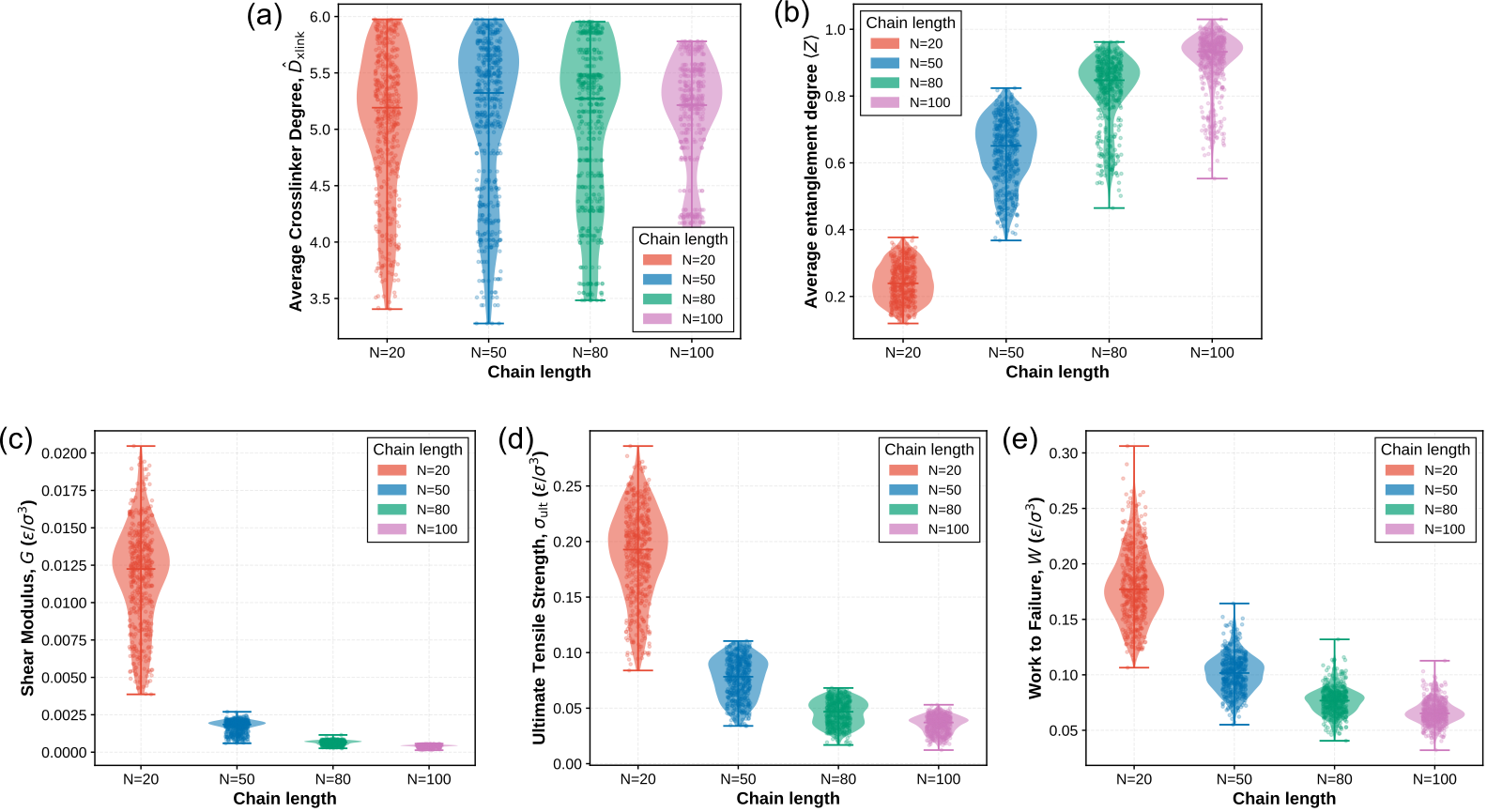}
\caption{\textbf{Architectural and mechanical composition of the training dataset by chain length.}
\textbf{(a)} Average crosslinker degree $\hat{D}_{\mathrm{xlink}}$, sampled independently of chain length so that chemical connectivity spans a comparable range for every $N$.
\textbf{(b)} Average entanglement degree per chain $\langle Z \rangle$, which increases monotonically from $0.24$ at $N{=}20$ to $0.91$ at $N{=}100$, consistent with the four chain lengths straddling the Kremer--Grest entanglement length $N_e \approx 85$.
\textbf{(c--e)} Shear modulus $G$, ultimate tensile strength $\sigma_{\mathrm{ult}}$, and work to failure $W$, each decreasing with chain length so that short-chain networks occupy the stiff, strong, and tough corner of the dataset.
Distributions span the four chain lengths $N{=}20$, $50$, $80$, $100$; each point is a single network ($n=2{,}000$ networks in total), and violins show the kernel density estimate with horizontal bars marking the median and interquartile range. Mechanical quantities are in reduced Lennard--Jones units ($\epsilon/\sigma^{3}$).}
\label{fig:si_dataset}
\end{figure*}

Supplementary Fig.~\ref{fig:si_dataset} summarizes the architectural and mechanical composition of the 2,000-network dataset resolved by chain length. Crosslinker functionality was sampled independently of chain length and spans a comparable range for every $N$ (Supplementary Fig.~\ref{fig:si_dataset}a), so that chemical connectivity and chain length vary as separable design axes. Entanglement connectivity instead increases monotonically with chain length, rising from $0.24$ entanglements per chain at $N = 20$ to $0.91$ at $N = 100$ (Supplementary Fig.~\ref{fig:si_dataset}b), consistent with the four chain lengths straddling the Kremer--Grest entanglement length $N_e \approx 85$. The corresponding mechanical response narrows and softens as chain length grows, with shear modulus, ultimate tensile strength, and work to failure all decreasing from $N = 20$ to $N = 100$ (Supplementary Fig.~\ref{fig:si_dataset}c--e). The short-chain networks occupy the stiff, strong, and tough corner of the dataset and carry most of its mechanical variance, while the long-chain networks cluster into a compliant, weak regime. This distribution defines the topology--response space over which the surrogate is trained and evaluated.

% ------------------------------------------------------------
\section{Graph construction and feature normalization}\label{sec:si_graph}
% ------------------------------------------------------------

Physical entanglements are identified from the equilibrated CGMD configurations by primitive-path analysis with the Z1+ algorithm \cite{kroger2023z1+}, which returns the entanglement partners of each chain. Each entanglement is entered as a single undirected edge between the two participating chain nodes, so entanglements and chemical crosslinks are carried by the same node population and require no auxiliary slip-link constructs. The resulting graphs contain between $10^{3}$ and $10^{4}$ nodes, one to two orders of magnitude smaller than the corresponding particle systems of $6.4\times10^{4}$ to $1.1\times10^{5}$ beads.

Node features are drawn from a nested family of feature sets, so that a single implementation supports the production configuration, the connectivity-only configuration used for screening, and the ablation variants of \ref{sec:si_ablation} without changing the architecture. The production set is the seven-dimensional $E(3)$-invariant descriptor of equation~(1) of the main text. The connectivity-only set retains the four features computable from the network graph before simulation, namely the crosslinker indicator, the chain length, the chemical degree, and the physical degree.

All node features, edge labels, strains, and stresses are standardized by $z$-score normalization, $\tilde{x} = (x - \mu)/(s + 10^{-6})$, with $\mu$ and $s$ computed exclusively over the unique training graphs and their associated stress--strain trajectories. Computing node- and edge-feature statistics over unique graphs prevents networks with longer stress--strain trajectories from dominating the normalization. Predictions are unnormalized before any physical-unit metric is reported, and the stress standard deviation $s_\sigma$ of the training set is retained because it sets the physical scale of the log-variance clamp discussed in \ref{sec:si_uq}.

% ------------------------------------------------------------
\section{Ablation study}\label{sec:si_ablation}
% ------------------------------------------------------------

To quantify each architectural component's contribution, seven controlled model variants were compared against a fixed baseline, each differing from it by a single design modification. The baseline is the production configuration of Supplementary Table~\ref{tab:config}, namely three message-passing layers, two attention heads, the seven-dimensional set of $E(3)$-invariant node features, global mean pooling, Gaussian noise injection ($\sigma = 0.01$) on the pooled graph embedding during training, and a heteroscedastic output head. All eight runs share the same held-out split (1400 train / 200 validation / 400 test, fixed random seed), so differences in Supplementary Table~\ref{tab:ablation_full} isolate the effect of the varied component alone.

\begin{table}[htbp]
\centering
\caption{Ablation study results across architectural variants. The baseline uses the full seven-dimensional $E(3)$-invariant node descriptor set, three message-passing layers, two attention heads, global mean pooling, embedding-noise regularization ($\sigma=0.01$), and a heteroscedastic output head. The inverse-design subset comprises the four node features obtainable from topology alone, without an equilibrated configuration. Best value per metric in \textbf{bold}.}
\label{tab:ablation_full}
\setlength{\tabcolsep}{4pt}
\begin{tabular}{lcccccccc}
\toprule
Run Description & $L$ & $H$ & Edge-Zero & $\sigma_\text{noise}$ & Hetero & $R^2$ & MAE & RMSE \\
\midrule
Full invariant set (\textit{baseline}) & 3 & 2 & F & 0.01 & T & \textbf{0.934} & 0.00297 & \textbf{0.00778} \\
Inverse-design feature subset & 3 & 2 & F & 0.01 & T & 0.922 & 0.00319 & 0.00835 \\
COM coordinates (breaks $E(3)$) & 3 & 2 & F & 0.01 & T & 0.916 & 0.00306 & 0.00874 \\
Zero bond-type signal & 3 & 2 & T & 0.01 & T & 0.926 & 0.00304 & 0.00822 \\
No embedding-noise regularization & 3 & 2 & F & 0.00 & T & 0.933 & 0.00297 & 0.00781 \\
Deterministic head (no aleatoric UQ) & 3 & 2 & F & 0.01 & F & 0.902 & 0.00362 & 0.00945 \\
2-layer GNN & 2 & 2 & F & 0.01 & T & 0.930 & 0.00297 & 0.00797 \\
4-layer GNN & 4 & 2 & F & 0.01 & T & 0.933 & \textbf{0.00293} & 0.00784 \\
\bottomrule
\end{tabular}
\end{table}

\paragraph{Node feature representation.}
Augmenting the seven invariant descriptors with absolute center-of-mass coordinates breaks $E(3)$ invariance and reduces performance across all three metrics ($R^2$: $0.934 \rightarrow 0.916$, MAE: $0.00297 \rightarrow 0.00306$, RMSE: $0.00778 \rightarrow 0.00874$). Absolute positional information therefore not only fails to help but measurably hurts, while sacrificing the representation's $E(3)$ symmetry. The seven-feature invariant descriptor set ($\mathbb{I}_{\mathrm{xlinker}}$, $\ell_i$, $\ell_{c,i}$, $R_{g,i}$, chemical degree, physical degree, fractional extension) is therefore retained in the production architecture.

\paragraph{Inverse-design feature subset.}
Three of the seven production features, the contour length $\ell_{c,i}$, the radius of gyration $R_{g,i}$, and the fractional extension $\lambda_i$, are conformational quantities that require an equilibrated configuration and are therefore unavailable for candidate topologies that have not been simulated. The screening and inverse-design model instead uses the four features obtainable from connectivity alone ($\mathbb{I}_{\mathrm{xlinker}}$, $\ell_i$, chemical degree, physical degree). Removing the three conformational descriptors retains most of the predictive power of the full invariant set, with $R^2$ falling from $0.934$ to $0.922$ and RMSE rising from $0.00778$ to $0.00835$. The residual gap is comparable in magnitude to zeroing the edge-type signal or adding absolute center-of-mass coordinates, and remains well inside the accuracy required for ranking candidates by predicted response. Connectivity and per-chain length therefore carry most of the signal that the conformational descriptors supply, so the inverse-design pipeline operates on topology alone at a modest and quantified accuracy cost.

\paragraph{Edge-type encoding.}
Zeroing the bond-type signal produces a moderate but consistent degradation relative to baseline ($R^2$: $0.934 \rightarrow 0.926$, MAE: $0.00297 \rightarrow 0.00304$, RMSE: $0.00778 \rightarrow 0.00822$), indicating that explicit bond-type embeddings carry usable predictive signal beyond what is already implicit in graph connectivity and local topology. Bond-type information is retained both because it measurably improves accuracy on the present dataset and because it preserves extensibility to polymer systems with multiple chemically or mechanically distinct interaction types, such as reversible crosslinks, sacrificial bonds, hydrogen-bonding networks, nanoparticle--polymer interfaces, or mixed covalent and non-covalent interactions, where explicit edge-type distinctions may become mechanistically important.

\paragraph{Embedding-noise regularization.}
Gaussian noise ($\sigma = 0.01$) is injected into the pooled graph embedding during training as a mild regularizer. Removing it entirely ($\sigma = 0$) has a negligible effect on held-out performance ($R^2$: $0.934 \rightarrow 0.933$, MAE: $0.00297 \rightarrow 0.00297$, RMSE: $0.00778 \rightarrow 0.00781$), indicating that this term is not a load-bearing component of the architecture at the present dataset size. It is retained as a low-cost, non-harmful safeguard against overfitting.

\paragraph{Heteroscedastic uncertainty quantification.}
Replacing the heteroscedastic output head with a deterministic, MSE-trained head degrades predictive performance across all metrics ($R^2$: $0.934 \rightarrow 0.902$, MAE: $0.00297 \rightarrow 0.00362$, RMSE: $0.00778 \rightarrow 0.00945$). The heteroscedastic formulation therefore improves point-prediction accuracy while also providing per-prediction aleatoric uncertainty estimates.

\paragraph{Message-passing depth.}
Varying the number of message-passing layers around the baseline of three produces small changes in performance. The two-layer variant is uniformly, if slightly, worse than baseline ($R^2 = 0.930$, MAE $= 0.00297$, RMSE $= 0.00797$), while the four-layer variant achieves the lowest MAE of any run ($0.00293$) but a marginally lower $R^2$ and higher RMSE than the three-layer baseline ($0.933$ versus $0.934$, $0.00784$ versus $0.00778$). Three layers is therefore a reasonable choice, consistent with the limited number of aggregation steps needed to propagate structural information across these polymer-network graphs.

% ------------------------------------------------------------
\section{Model and training configuration}\label{sec:si_config}
% ------------------------------------------------------------

Supplementary Table~\ref{tab:config} lists the complete configuration of the production model, which corresponds to the hidden-width-$64$ variant identified as the best single-parameter setting in the sensitivity sweep of \ref{sec:si_hyperparam} and used as the baseline for the ablation study of \ref{sec:si_ablation}. Only one setting differs from the sweep baseline of Supplementary Table~\ref{tab:hyperparam_full}, namely the hidden width, raised from $32$ to $64$. All other settings are shared, so the sweep and ablation results are directly comparable to the production model.

\begin{table}[htbp]
\centering
\caption{Complete architecture and training configuration of the production TANGO model. Dropout probabilities are listed at the point of application. Widths are given as input$\rightarrow$output dimensions.}
\label{tab:config}
\setlength{\tabcolsep}{6pt}
\begin{tabular}{lll}
\toprule
Stage & Setting & Value \\
\midrule
Input & Node feature dimension & $7$ \\
      & Edge label dimension & $1$ \\
      & Feature standardization & $z$-score over unique training graphs \\
\addlinespace
Edge embedding & Width & $1\rightarrow16$ \\
               & Activation / dropout & ReLU / $0.05$ \\
\addlinespace
Graph encoder & Message-passing layers $L$ & $3$ \\
              & Attention heads $H$ & $2$ (averaged) \\
              & Hidden width $d_g$ & $64$ \\
              & Normalization & LayerNorm after aggregation \\
              & Activation / dropout & ReLU / $0.1$ \\
              & Residual connections & layers $\ell > 1$ \\
\addlinespace
Pooling & Operator & global mean \\
        & Embedding dimension & $64$ \\
        & Embedding dropout (train only) & $0.1$ \\
        & Embedding noise (train only) & $\sigma_{\mathrm{embed}} = 0.01$ \\
\addlinespace
Strain encoder & Widths & $1\rightarrow64\rightarrow64\rightarrow32$ \\
               & Normalization / activation & LayerNorm / ReLU \\
               & Dropout & $0.1$ (first hidden layer) \\
\addlinespace
Decoder & Trunk widths & $96\rightarrow64\rightarrow32$ \\
        & Dropout & $0.1$, then $0.05$ \\
        & Output heads & mean, log-variance (linear) \\
        & Log-variance clamp & $[-6, +6]$ \\
\addlinespace
Training & Loss & Gaussian negative log-likelihood \\
         & Optimizer & AdamW \\
         & Learning rate & $1\times10^{-4}$ (floor $1\times10^{-6}$) \\
         & Weight decay & $1\times10^{-5}$ \\
         & Schedule & cosine annealing, warm restarts $T_0 = 30$ \\
         & Batch size & $32$ \\
         & Gradient clipping & unit norm \\
         & Precision & mixed, dynamic loss scaling \\
         & Early stopping & patience $100$, $\delta = 10^{-6}$ \\
         & Maximum epochs & $5000$ \\
         & Random seed & $42$ \\
         & Split (networks) & $1400$ / $200$ / $400$ \\

\addlinespace
Inference & Monte Carlo dropout passes $T$ & $30$ \\
\bottomrule
\end{tabular}
\end{table}

% ------------------------------------------------------------
\section{Rationale for architectural choices}\label{sec:si_rationale}
% ------------------------------------------------------------

\paragraph{Attention-based message passing.} Graph attention was chosen over alternative message-passing schemes, such as GIN, GraphSAGE, and generic message-passing networks, for two reasons specific to polymer-network mechanics. First, the edge-conditioned attention mechanism learns neighbor-importance weights from the edge embedding, allowing chemical crosslinks and physical entanglements to contribute differently to load transfer. Second, attention-based aggregation is permutation-equivariant with respect to node ordering, so graph embeddings are independent of arbitrary molecule indexing.

\paragraph{Residual message passing.} Residual connections beyond the first layer stabilize optimization by preserving gradient flow through the message-passing stack, and they change what successive layers represent. Each layer acts as an additive refinement that incorporates information from longer paths through the network without overwriting the shorter-range context established by earlier layers. This matches the multiscale nature of polymer-network mechanics, in which the response of a constituent depends jointly on its immediate connectivity and on its embedding in the larger load-bearing topology.

\paragraph{Heteroscedastic output.} The per-strain learned variance is motivated by the physics of the response. Polymer-network stress--strain curves exhibit a three-regime structure whose intrinsic stochasticity varies across strain. The initial elastic regime is essentially deterministic, with only small variations between replicates arising from thermal fluctuations of the entropic chains. The nonlinear elastic regime is topology-sensitive but reproducible across replicates of the same network. The fracture regime is instead dominated by stochastic, thermally activated chain rupture under load \cite{mulderrig2023statistical,stevens2001interfacial}, where small differences in initial bead configurations and thermal noise amplify into divergent failure trajectories, producing irreducible replicate-to-replicate variability within a single CGMD ensemble.

A homoscedastic model that assumes a single noise level across all strains is therefore mis-specified. If the noise scale is set by the elastic regime, fracture residuals are underweighted, and if it is set by the fracture regime, the elastic response is oversmoothed. The variance head resolves this mismatch by learning the strain-dependent noise directly from the data, and through the precision-weighted negative log-likelihood the model automatically downweights fracture-regime samples whose underlying physics is intrinsically stochastic \cite{kendall2017uncertainties}. The uncertainty head therefore serves both as a probabilistic output and as an adaptive mechanism for handling irreducible fracture variability that no deterministic surrogate can capture. The measured benefit is reported in \ref{sec:si_ablation}, where replacing the heteroscedastic head with a deterministic, mean-squared-error-trained head degrades every accuracy metric.

\paragraph{Log-variance parameterization.} Predicting the log-variance guarantees positivity and improves numerical stability during optimization \cite{nix1994estimating,seitzer2022pitfalls,skafte2019reliable}. Clamping the log-variance further constrains the predictive precision, preventing numerically unstable regimes in which the model becomes either overconfident or assigns unrealistically large uncertainty. The reporting consequence of the lower clamp is quantified in \ref{sec:si_uq}.

% ------------------------------------------------------------
\section{Hyperparameter sensitivity study}\label{sec:si_hyperparam}
% ------------------------------------------------------------

A controlled sweep quantified the model's sensitivity to core training and capacity hyperparameters, namely learning rate, hidden-layer width, message-passing depth, number of attention heads, and batch size. The fixed sweep baseline uses three message-passing layers, two attention heads, a graph and node hidden dimension of 32, dropout and embedding dropout of $0.1$, embedding-noise regularization $\sigma = 0.01$, global mean pooling, a heteroscedastic output head, the AdamW optimizer at $\mathrm{lr} = 1\times10^{-4}$, batch size 32, and a cosine learning-rate schedule. Each run varies a single hyperparameter from this baseline, and four combination runs vary two or three at once to probe non-additive interactions. All runs use the same held-out split as the ablation study (1400 train / 200 validation / 400 test), so differences in Supplementary Table~\ref{tab:hyperparam_full} isolate the effect of the varied hyperparameter alone. The hidden-width-$64$ run of this sweep is the production configuration of Supplementary Table~\ref{tab:config}.

\begin{table}[htbp]
\centering
\caption{Hyperparameter sensitivity study results. The sweep baseline uses $\mathrm{lr}=1\times10^{-4}$, hidden width $d=32$, dropout $=0.1$, three message-passing layers, two attention heads, and batch size 32. Best value per metric in \textbf{bold}.}
\label{tab:hyperparam_full}
\setlength{\tabcolsep}{4pt}
\begin{tabular}{lccccccccc}
\toprule
Run Description & lr & $d$ & Dropout & $L$ & $H$ & Batch & $R^2$ & MAE & RMSE \\
\midrule
$\mathrm{lr}=1\times10^{-5}$ & 1e-5 & 32 & 0.1 & 3 & 2 & 32 & 0.907 & 0.00352 & 0.00921 \\
$\mathrm{lr}=5\times10^{-4}$ & 5e-4 & 32 & 0.1 & 3 & 2 & 32 & 0.924 & 0.00317 & 0.00832 \\
Baseline ($\mathrm{lr}=1\times10^{-4}$) & 1e-4 & 32 & 0.1 & 3 & 2 & 32 & 0.918 & 0.00322 & 0.00866 \\
Width $d=64$ (production) & 1e-4 & 64 & 0.1 & 3 & 2 & 32 & \textbf{0.934} & 0.00297 & \textbf{0.00778} \\
Width $d=128$ & 1e-4 & 128 & 0.1 & 3 & 2 & 32 & 0.932 & 0.00292 & 0.00789 \\
Dropout $=0.2$ & 1e-4 & 32 & 0.2 & 3 & 2 & 32 & 0.893 & 0.00408 & 0.00988 \\
2-layer GNN & 1e-4 & 32 & 0.1 & 2 & 2 & 32 & 0.905 & 0.00372 & 0.00930 \\
4-layer GNN & 1e-4 & 32 & 0.1 & 4 & 2 & 32 & 0.916 & 0.00344 & 0.00877 \\
1 attention head & 1e-4 & 32 & 0.1 & 3 & 1 & 32 & 0.902 & 0.00329 & 0.00945 \\
4 attention heads & 1e-4 & 32 & 0.1 & 3 & 4 & 32 & 0.908 & 0.00353 & 0.00915 \\
Batch size $=16$ & 1e-4 & 32 & 0.1 & 3 & 2 & 16 & 0.929 & 0.00312 & 0.00803 \\
Batch size $=128$ & 1e-4 & 32 & 0.1 & 3 & 2 & 128 & 0.916 & 0.00335 & 0.00876 \\
Width $128$ + 4-layer & 1e-4 & 128 & 0.1 & 4 & 2 & 32 & 0.921 & 0.00301 & 0.00848 \\
Width $128$ + 4 heads & 1e-4 & 128 & 0.1 & 3 & 4 & 32 & 0.930 & \textbf{0.00288} & 0.00797 \\
4-layer + 4 heads & 1e-4 & 32 & 0.1 & 4 & 4 & 32 & 0.888 & 0.00392 & 0.01011 \\
Width $128$ + 4-layer + 4 heads & 1e-4 & 128 & 0.1 & 4 & 4 & 32 & 0.926 & 0.00298 & 0.00821 \\
\bottomrule
\end{tabular}
\end{table}

\paragraph{Learning rate.}
Reducing the learning rate an order of magnitude below baseline ($1\times10^{-5}$) degrades performance substantially ($R^2$: $0.918 \rightarrow 0.907$, RMSE: $0.00866 \rightarrow 0.00921$), consistent with underfitting within the fixed patience and epoch budget. Raising it to $5\times10^{-4}$ instead improves on the baseline across all three metrics ($R^2 = 0.924$, MAE $= 0.00317$, RMSE $= 0.00832$), indicating that the baseline rate of $1\times10^{-4}$ is conservative for this architecture and dataset size. It was retained for consistency with the ablation study.

\paragraph{Model width.}
Increasing the shared graph and node hidden dimension above the baseline value of 32 improves accuracy at both tested widths. $d=64$ yields the best $R^2$ ($0.934$) and RMSE ($0.00778$) of any single-parameter variant in the sweep, while $d=128$ reaches a comparable $R^2$ ($0.932$) and the lowest MAE among non-combination runs ($0.00292$). The gain from $32\rightarrow64$ exceeds that from $64\rightarrow128$, suggesting that the baseline width under-parameterizes the model and that returns diminish before $d=128$. The $d=64$ setting was therefore adopted for the production model.

\paragraph{Dropout.}
Increasing dropout from the baseline $0.1$ to $0.2$, applied identically to the layer and embedding dropout, degrades performance across all three metrics ($R^2$: $0.918 \rightarrow 0.893$, MAE: $0.00322 \rightarrow 0.00408$, RMSE: $0.00866 \rightarrow 0.00988$), the largest single-parameter degradation in the sweep. This indicates that the model is capacity-limited at baseline width, so additional regularization at this dataset size is actively harmful.

\paragraph{Message-passing depth.}
Both shallower ($L=2$) and deeper ($L=4$) networks underperform the three-layer baseline. The two-layer variant shows the larger drop ($R^2 = 0.905$, RMSE $= 0.00930$), while the four-layer variant is closer to baseline ($R^2 = 0.916$, RMSE $= 0.00877$) but still does not exceed it.

\paragraph{Attention heads.}
Reducing to a single attention head gives the second-largest RMSE among the single-parameter runs ($0.00945$, after dropout $=0.2$) and an $R^2$ of $0.902$, while four heads give a smaller degradation relative to the two-head baseline ($R^2 = 0.908$, RMSE $= 0.00915$). Two heads therefore remain a reasonable operating point, with performance degrading in both directions away from it.

\paragraph{Batch size.}
Halving the batch size to 16 improves on the baseline across all three metrics ($R^2$: $0.918 \rightarrow 0.929$, MAE: $0.00322 \rightarrow 0.00312$, RMSE: $0.00866 \rightarrow 0.00803$), consistent with the regularizing effect of noisier gradient estimates at small batch size on this dataset scale. Quadrupling it to 128 instead degrades performance slightly ($R^2 = 0.916$, RMSE $= 0.00876$).

\paragraph{Combined perturbations.}
The four combination runs reveal non-additive interactions among width, depth, and head count. Pairing increased width with increased depth (width $128$ + 4-layer) or with more heads (width $128$ + 4 heads) both perform competitively ($R^2 = 0.921$ and $0.930$, respectively), the latter nearly matching the best single-parameter width variant. Combining increased depth with more heads \emph{without} the accompanying width increase (4-layer + 4 heads) instead produces the worst result in the sweep ($R^2 = 0.888$, RMSE $= 0.01011$), underperforming either perturbation alone ($L=4$: $R^2=0.916$, $H=4$: $R^2=0.908$). Adding width back to that configuration (width $128$ + 4-layer + 4 heads) largely recovers performance ($R^2 = 0.926$, RMSE $= 0.00821$), indicating that raising depth and head count together without enough channel width to support them is an unfavorable combination.

% ------------------------------------------------------------
\section{Baseline model implementations}\label{sec:si_baselines}
% ------------------------------------------------------------

\paragraph{Feed-forward stress predictor (FFNN).} The FFNN baseline replaces TANGO's graph attention encoder and graph pooling with a feed-forward trunk operating on the pooled node descriptor, using a linear projection to hidden width $64$ followed by two residual blocks with layer normalization, ReLU, and dropout ($p = 0.1$). Embedding dropout ($p_{\mathrm{embed}} = 0.1$) and additive training noise ($\sigma_{\mathrm{embed}} = 10^{-2}$) are applied to the encoded representation, mirroring TANGO's post-pooling regularization. The strain encoder, decoder trunk, and heteroscedastic mean and log-variance heads have the same structure as in TANGO and are sized to the same hidden width ($1\!\rightarrow\!64\!\rightarrow\!64\!\rightarrow\!32$ strain encoder, $96\!\rightarrow\!64\!\rightarrow\!32$ decoder trunk), so the FFNN differs from TANGO only in the absence of message passing over graph structure.

\paragraph{Structure-to-property predictor (S2P).} The S2P baseline regresses three scalar mechanical quantities, the shear modulus, the ultimate tensile strength, and the work to failure, directly from the same pooled descriptor. It shares the FFNN's feature encoder and residual hidden trunk but replaces the strain-conditioned decoder with three independent two-layer prediction heads, one per property. S2P is therefore not a curve predictor. It provides a strong scalar-property reference that is free to specialize to each property in isolation.

% ------------------------------------------------------------
\section{Parity analysis of pointwise and property-level predictions}\label{sec:si_parity}
% ------------------------------------------------------------

\begin{figure*}[t]
\centering
\includegraphics[width=0.8\textwidth]{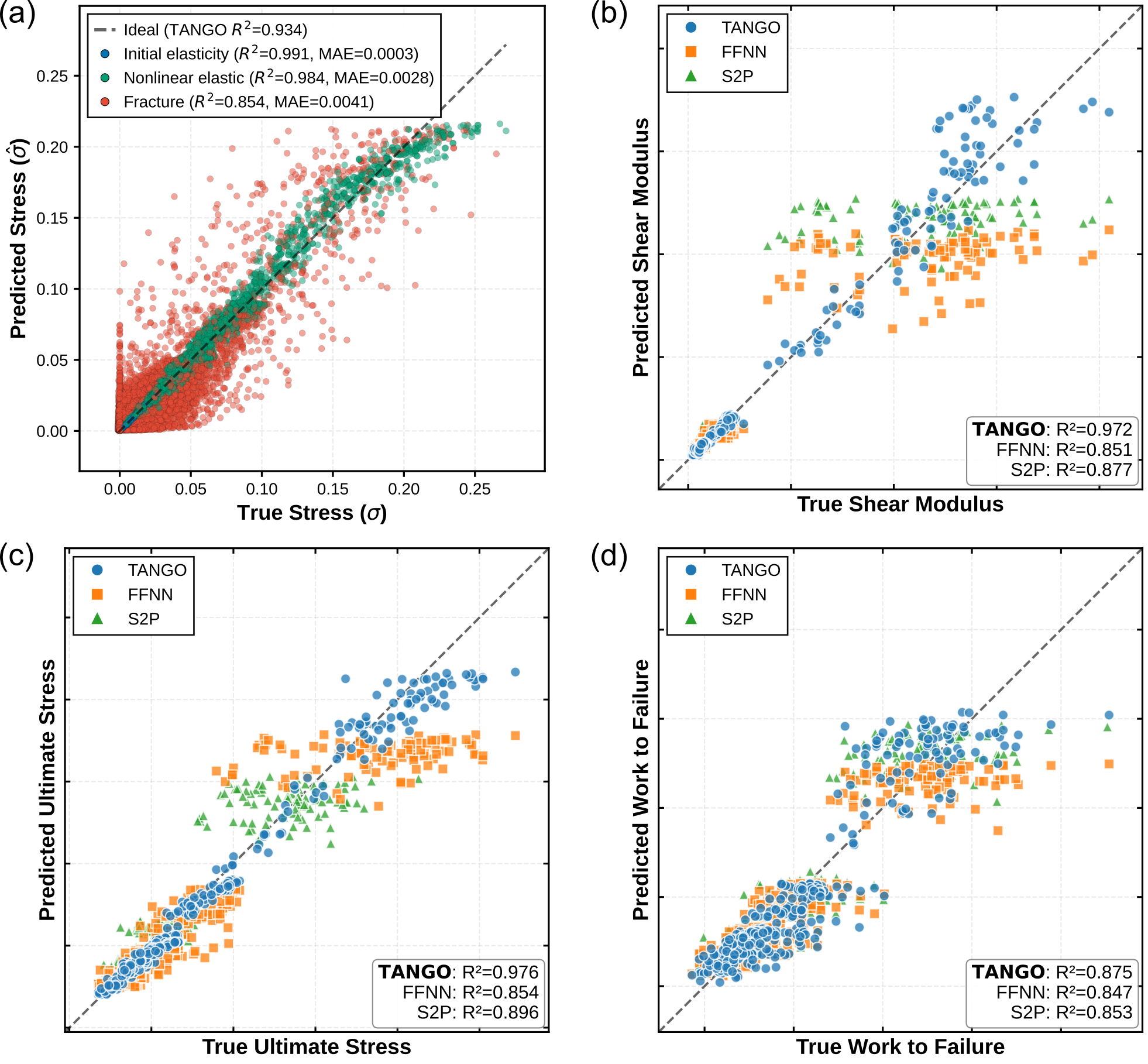}
\caption{\textbf{Parity analysis for pointwise stress and derived mechanical properties.}
\textbf{(a)} Pointwise stress parity over all (graph, strain) pairs of the held-out test set, colored by deformation regime. The dashed line is exact agreement in all panels. 
\textbf{(b--d)} Predicted against ground-truth shear modulus, ultimate stress, and work to failure for TANGO and the two topology-agnostic baselines ($n=400$ held-out test networks). Properties are extracted post hoc from the predicted curves for TANGO and FFNN and predicted directly for S2P. Stresses and moduli are in reduced Lennard--Jones units ($\epsilon/\sigma^{3}$).}

\label{fig:si_parity}
\end{figure*}

Supplementary Fig.~\ref{fig:si_parity} reports the parity relationships underlying the accuracy claims of the main text, at both the pointwise and the property level, for TANGO and the two topology-agnostic baselines of \ref{sec:si_baselines}. Pointwise stress parity over all (graph, strain) test pairs gives $R^{2} = 0.934$ (Supplementary Fig.~\ref{fig:si_parity}a), and resolving the same pairs by deformation regime recovers the regime structure of Fig.~2b of the main text, with $R^{2} = 0.991$ and MAE $= 0.0003$ in the initial elastic regime, $R^{2} = 0.984$ and MAE $= 0.0028$ in the nonlinear elastic regime, and $R^{2} = 0.854$ and MAE $= 0.0041$ in the fracture regime. The residual scatter is concentrated almost entirely in the fracture regime, where predictions near zero stress coexist with realized stresses across the full range of the dataset, consistent with the timing of rupture rather than its magnitude being the dominant source of error.

Property-level parity is reported for the shear modulus, the ultimate stress, and the work to failure (Supplementary Fig.~\ref{fig:si_parity}b--d). TANGO attains $R^{2} = 0.972$, $0.976$, and $0.875$ for the three properties, against $0.851$, $0.854$, and $0.847$ for the FFNN baseline and $0.877$, $0.896$, and $0.853$ for the S2P baseline. TANGO ranks first under both metrics, but the ordering of the two baselines differs, and so does the size of the gap. The clearest case is the shear modulus, for which S2P reaches $R^{2} = 0.877$ yet a median absolute percentage error of $34.1\%$. The two metrics answer different questions. The coefficient of determination is dominated by the between-cohort variance in modulus, which spans roughly two orders of magnitude across chain lengths, so a model that places each network in the correct cohort scores well without resolving structure within it. The percentage error instead normalizes by the true value of each network, so it exposes exactly that within-cohort resolution. The visible signature of this behavior is the clustering of the S2P predictions into horizontal bands in Supplementary Fig.~\ref{fig:si_parity}b, indicating predictions that collapse toward a cohort-level mean. Both metrics are therefore reported, with the percentage error carried in the main text because ranking candidate topologies in a screening workflow requires resolution within a cohort.

% ------------------------------------------------------------
\section{Strain-resolved predictive uncertainty}\label{sec:si_uq}
% ------------------------------------------------------------

\begin{figure}[htbp]
\centering
\includegraphics[width=0.72\textwidth]{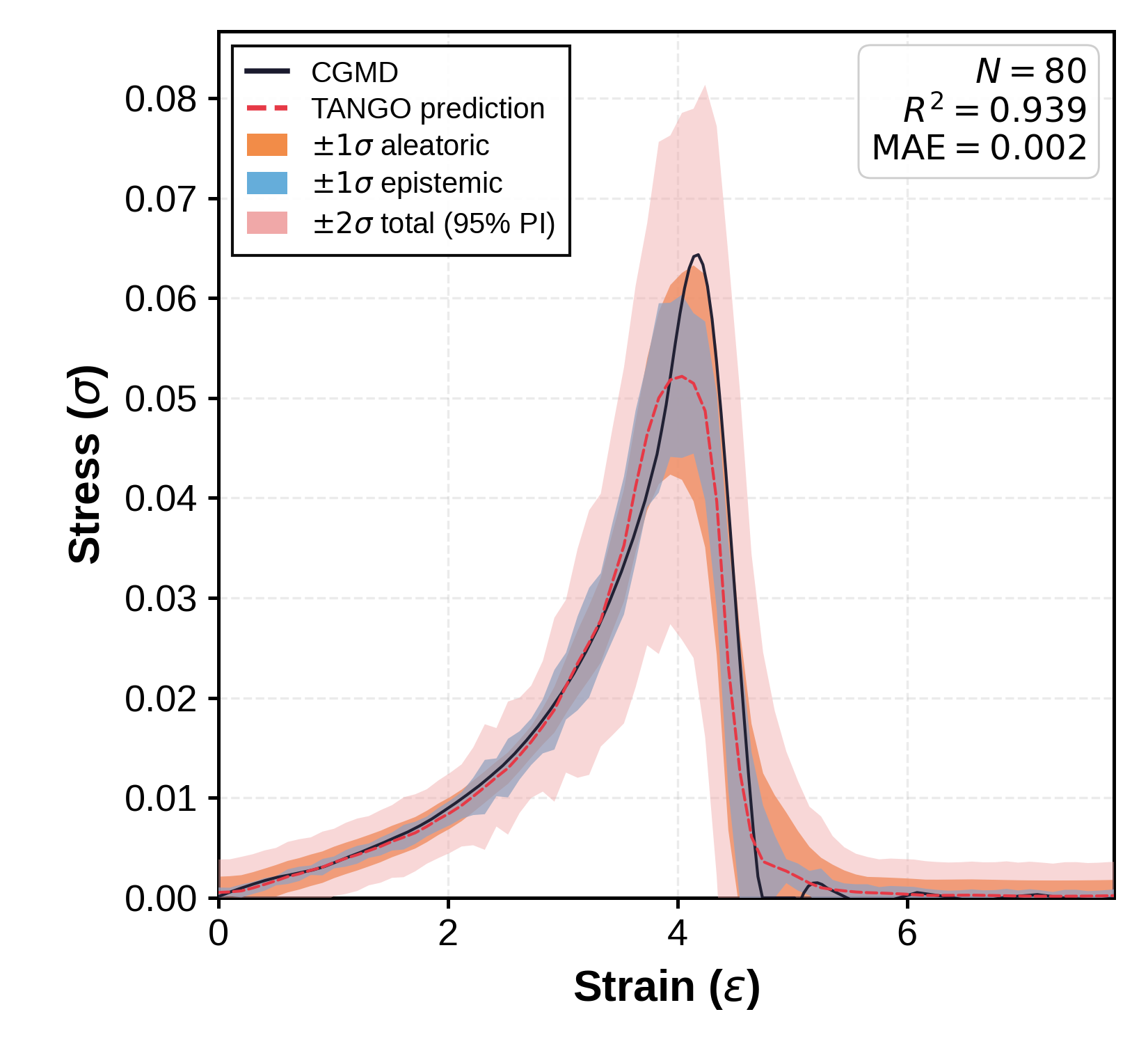}
\caption{\textbf{Strain-resolved predictive uncertainty for a representative held-out network.} Predicted mean (dashed) against the CGMD reference (solid) for a single $N = 80$ test network, with the aleatoric ($\pm1\sigma_{\mathrm{ale}}$), epistemic ($\pm1\sigma_{\mathrm{epi}}$), and total ($\pm2\sigma_{\mathrm{tot}}$, approximately $95\%$ prediction interval) bands overlaid in that order. The total standard deviation $\sigma_{\mathrm{tot}}$ is smallest through the elastic response, rising from $1.7\times10^{-3}$ to $1.28\times10^{-2}$ at the stress maximum before falling again after failure. The epistemic band is largely occluded by the wider aleatoric band except on the approach to the peak, where it becomes the larger of the two and carries $64.7\%$ of the total variance. Curve-level metrics for this network are quoted inset and are not the aggregate test-set values. The residual band width as $\varepsilon \to 0$ is set by the lower clamp on the predicted log-variance and not by a learned noise scale. Stresses are in reduced Lennard--Jones units ($\epsilon/\sigma^3$).}
\label{fig:si_uq}
\end{figure}

Supplementary Fig.~\ref{fig:si_uq} resolves the predicted uncertainty across strain for a representative held-out network ($N = 80$, $R^2 = 0.939$, MAE $= 0.002$). Total predictive uncertainty is not uniform along the response. It remains near a lower bound through the elastic and nonlinear elastic regimes, rises at the stress maximum near $\varepsilon = 4$, and relaxes toward the same initial bound once the network has failed. The predictive band therefore widens where the regime-resolved accuracy analysis places the largest error, and the widening is localized to failure onset.

The decomposition reorders between regimes. On the strain-hardening approach to the peak ($\varepsilon = 3$), epistemic variance overtakes aleatoric variance and accounts for $64.7\%$ of $\sigma_{\mathrm{tot}}^2$. This is the interval in which the response depends most strongly on the specific topology, so finite training coverage is the dominant limitation. At the stress maximum both components reach their largest values, $\sigma_{\mathrm{ale}} = 1.00\times10^{-2}$ and $\sigma_{\mathrm{epi}} = 7.98\times10^{-3}$, and aleatoric variance returns to dominance at $61.1\%$ of the total, consistent with rupture being set by weakest-link statistics that additional training data cannot remove. Through the post-peak plateau, aleatoric variance holds between $81\%$ and $94\%$ of the total, reflecting uncertainty in when the stress collapses.

The log-variance head is clamped to $[-6,6]$ during training and inference, imposing a nonzero lower bound on $\sigma_{\mathrm{ale}}$. This bound is active whenever the predicted stress approaches zero, so $\sigma_{\mathrm{ale}}$ represents an upper bound on the intrinsic noise and the aleatoric-to-epistemic ratio is not interpretable at these strains. Accordingly, the residual uncertainty band as $\varepsilon\to0$ in Supplementary Fig.~\ref{fig:si_uq} is set by the clamp instead of a learned noise scale. The uncertainty decomposition is therefore interpreted only near strain hardening, the peak, and the immediate post-peak regime, where both components are learned quantities.

% ------------------------------------------------------------
\section{Analysis of the learned representation}\label{sec:si_embed}
% ------------------------------------------------------------

Graph embeddings $\mathbf{g}$ were extracted from the trained production model in deterministic (dropout-free) inference mode, so that the analyzed representation is the one used for reported predictions as opposed to a single stochastic realization of it. Principal component analysis was fitted to the training embeddings alone, and both training and held-out test networks were then projected into that fixed coordinate system, so the test networks never influence the axes against which they are displayed. Topological descriptors were computed on the same graphs at the local (node-averaged) and global (whole-graph) scale, drawn from a pool curated in advance to minimize mutual redundancy, and ranked by Spearman rank correlation with the ground-truth work to failure within a single chain-length cohort. Restricting the correlation analysis to one cohort removes chain length as a confounder, since chain length is itself the dominant organizing variable of the embedding. The cohort used, $N = 80$, was selected as the chain length with the widest embedding spread by convex-hull area, so that within-cohort structural variation is largest. Descriptor rankings, sign predictions, and the cohort choice were fixed before the correlations were evaluated.

Constitutive walks trace a path through the learned representation itself, so the ordering of the sampled systems reflects the intrinsic geometry of the embedding and not an artifact of dimensionality reduction. A nearest-neighbor graph was constructed on the full, unprojected embeddings, an arc-length coordinate was defined along its largest connected component, and held-out test systems were sampled at fixed positions along that coordinate. The largest connected component spans the $N = 50$ to $N = 100$ networks, and the disconnection of the $N = 20$ population in this graph is itself the observation reported in the main text. The within-cohort walk instead orders the $N = 80$ test population by average entanglement degree and samples quantiles of that ordering. In both cases the sampled systems were selected before their predicted or simulated responses were inspected.

% ------------------------------------------------------------
\section{Generalization experiment design and absolute error levels}\label{sec:si_ood}
% ------------------------------------------------------------

Three generalization experiments withheld distinct regions of topology space along three physically meaningful axes, namely chain length, average crosslinker functionality, and average entanglement per chain. Each axis was partitioned a priori into a training region, a held-out test region, and an excluded buffer zone that separates the two and prevents boundary leakage, with a held-out fraction of $25\%$. Under interpolation, the test region lies interior to the training support, and under extrapolation it lies beyond it. Chain length is a discrete variable and was therefore held out at the cohort level. A separate model was trained for each split under the training protocol of the main text, so that no information from the withheld region enters through the model parameters.

Distribution shift is quantified as the standardized distance between the test and training distribution means, in units of the training standard deviation, computed on the node-pooled descriptor that defines each axis. Node-pooled statistics are the relevant granularity, because the encoder operates on nodes and a system-level summary can conceal a large shift in the node population. The structural interpretation of Fig.~4d of the main text uses the per-graph junction-degree distribution, summarized by its mean and its heterogeneity, so that networks assembled from familiar motifs are distinguished from networks whose motifs are individually familiar but globally uniform. Because the degree distribution follows from connectivity alone, it is computable for any candidate topology before its response is predicted, which is what makes the reliability criterion usable in a screening workflow.

\begin{figure*}[t]
\centering
\includegraphics[width=0.7\textwidth]{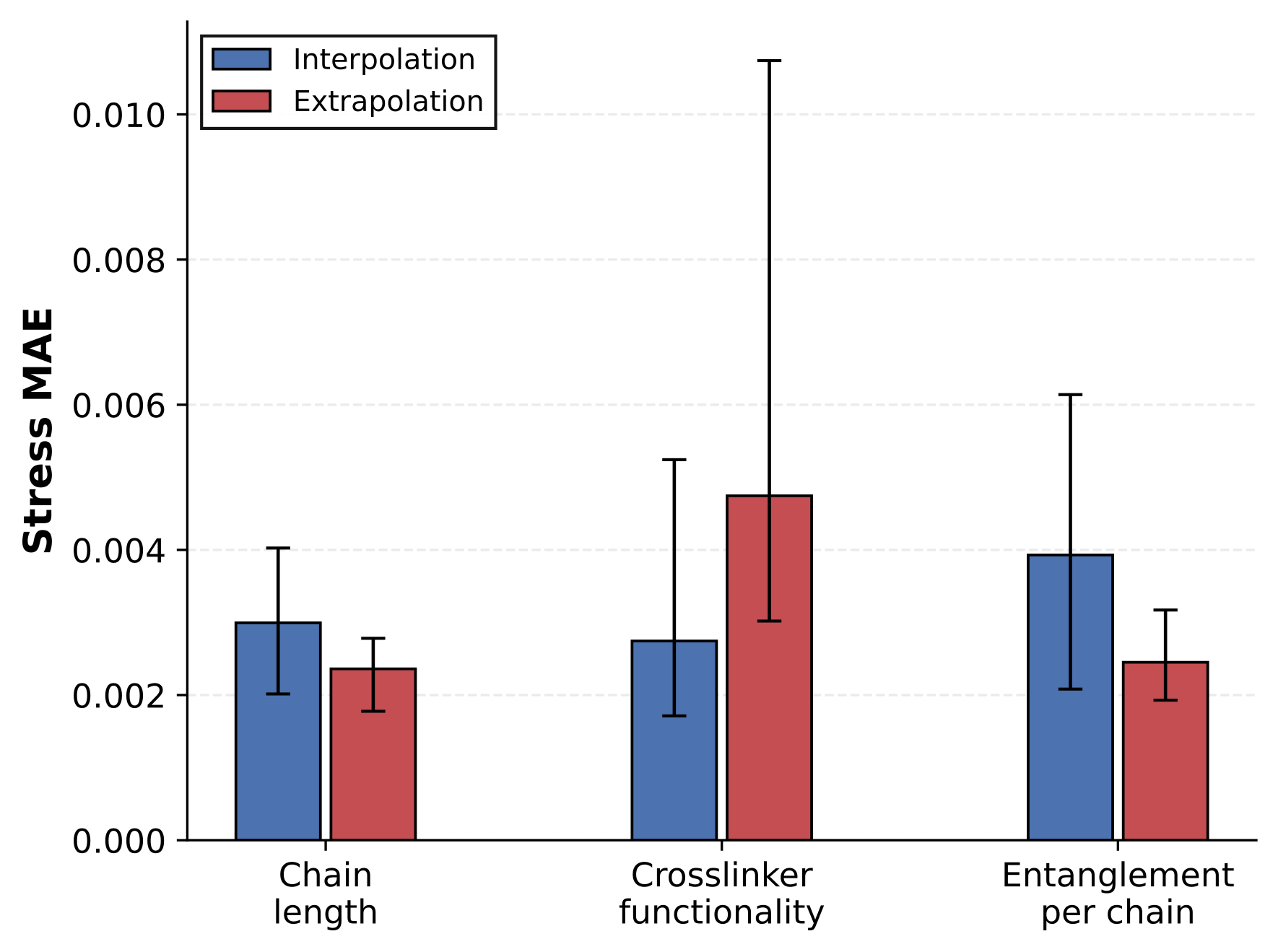}
\caption{\textbf{Absolute out-of-distribution error by generalization axis.}
Median stress MAE (error bars denote the interquartile range) for each generalization axis on the interpolation and extrapolation test sets. Stresses are in reduced Lennard--Jones units ($\epsilon/\sigma^3$).}
\label{fig:ood_sup_inf}
\end{figure*}

Supplementary Fig.~\ref{fig:ood_sup_inf} reports the absolute stress error underlying the relative ratios of Fig.~4c of the main text, for each of the three generalization axes under interpolation and extrapolation. If accuracy degraded with the size of the distribution shift, extrapolation error would exceed interpolation error on every axis. Instead, the ordering depends on the axis. For chain length and entanglement per chain, extrapolation MAE is lower than interpolation MAE, indicating that networks beyond the training range along these variables present no local structure the model has not already seen. Crosslinker functionality is the exception, with extrapolation raising the median MAE roughly $1.7\times$ above the interpolation baseline and widening its interquartile range. Functionality extrapolation drives nearly every junction toward a single high degree. These high-degree motifs appear in training, but not their organization into a globally homogeneous network. Generalization is therefore governed by whether the network-level composition of familiar motifs is itself familiar, not by the numerical distance between training and test distributions.

% ------------------------------------------------------------
\section{Screening, selection, and retrieval protocol}\label{sec:si_design}
% ------------------------------------------------------------

\paragraph{Screening representation.} The $20{,}000$-candidate library was screened with the connectivity-only feature subset, comprising the four node features obtainable without an equilibrated configuration ($\mathbb{I}_{\mathrm{xlinker}}$, $\ell_i$, chemical degree, physical degree), because the contour length, radius of gyration, and fractional extension require the simulation that the surrogate is intended to replace. The accuracy cost of this reduction is quantified in Supplementary Table~\ref{tab:ablation_full}. Each candidate was evaluated with $T = 30$ Monte Carlo dropout passes, yielding a predicted mean curve, its epistemic uncertainty, and the derived mechanical properties. Mechanical archetype labels were assigned by fixed $90$th and $10$th percentile cutoffs on single stress--strain descriptors of the screened population, and the cutoffs and descriptors were defined before the screen was run.

\paragraph{Selection of validation candidates.} Candidates promoted to CGMD validation were selected under rules fixed in advance. Eligibility was first restricted to systems whose mean Monte Carlo dropout epistemic uncertainty fell at or below the $75$th percentile of the library, removing the least confident quartile before any ranking. Two candidates were then taken from the $G$--$\varepsilon_{\mathrm{UTS}}$ Pareto frontier of the eligible set as stiffness-ductility balance points. Two further candidates were selected for novelty, quantified as the normalized log-log nearest-neighbor distance $d_{\mathrm{nn}}$ to the closest training network in the $G$--$\varepsilon_{\mathrm{UTS}}$ plane and restricted to systems predicted to lie outside the training envelope. The first of these is the deepest training-gap pick, and the second is the deepest training-gap pick in a different region of the plane, chosen to avoid the local cluster surrounding the first.

\paragraph{Retrieval against a prescribed response.} A hand-drawn target curve is resampled onto the common strain grid of the predicted curves, and every candidate is scored by the $L^2$ distance between its predicted mean curve and the target over the strain interval on which both are defined. The five top-ranked candidates per target were promoted to full CGMD validation. The novelty of a retrieval is reported as the percentile of its distance to the nearest training network within the distribution of training-set nearest-neighbor distances, computed in the same normalized coordinates as $d_{\mathrm{nn}}$. All validation simulations, for both the screening and the retrieval candidates, follow the generation, relaxation, and loading protocol of the main-text Methods and \ref{sec:si_simulation}.

\bibliography{sn-bibliography}